\documentclass[
reprint,
superscriptaddress,
nofootinbib,
amsmath,amssymb,
aps,
pra,
noeprint,
]{revtex4-2}

\usepackage{graphicx}
\usepackage[english]{babel}
\usepackage{appendix}
\usepackage{tabularx}
\usepackage{booktabs}
\usepackage{dcolumn}
\usepackage{bm}
\usepackage{xcolor}
\usepackage{booktabs,eqparbox}
\usepackage{braket}
\usepackage{dsfont}
\usepackage{placeins}
\usepackage{paralist}
\usepackage{comment}
\usepackage{multirow}
\usepackage[utf8]{inputenc}
\usepackage{pgfplots}
\usepackage{amsmath}
\usepackage{graphicx, import}
\usepackage{lipsum}
\usepackage{tikz}
\usepackage{csquotes}
\usepackage{quantikz}
\usetikzlibrary{shapes,arrows,fit, backgrounds, quantikz2}
\usepackage[colorlinks=true, allcolors=Lochinvar]{hyperref}
\usepackage{textgreek}
\usepackage{siunitx}
\usepackage[nolist,nohyperlinks]{acronym}
\DeclareUnicodeCharacter{2212}{−}
\usepgfplotslibrary{groupplots,dateplot}
\usetikzlibrary{patterns,shapes.arrows}
\pgfplotsset{compat=newest}

\makeatletter
\let\oldtheequation\theequation
\renewcommand\tagform@[1]{\maketag@@@{\ignorespaces#1\unskip\@@italiccorr}}
\renewcommand\theequation{(\oldtheequation)}
\makeatother

\definecolor{myRed}{HTML}{A3061E}
\definecolor{myBlue} {RGB} {0,63,119}
\definecolor{myYellow} {cmy} {0,0.263,0.741}
\definecolor{myGreen}{HTML}{0B6E4F}
\definecolor{FAU}{RGB}{0,56,101}
\definecolor{gray75}{gray}{0.75}
\colorlet{myOrange} {myYellow!60!myRed}
\colorlet{myViolet}{myRed!50!myBlue!80}
\definecolor{Lochinvar}{RGB}{49, 160, 143}

\renewcommand{\Re}{\mathfrak{Re}}

\newcommand{\imag}{\mathrm{i}}
\newcommand{\lb}{\left[} 
\newcommand{\rb}{\right]}
\newcommand{\lp}{\left(} 
\newcommand{\rp}{\right)}

\newcommand{\lno}{\left.}
\newcommand{\rno}{\right.}
\newcommand{\labs}{\left|}
\newcommand{\rabs}{\right|}

\newcommand{\tr}{\mathrm{tr}}

\addto\extrasenglish{%
}

\addto\extrasenglish{%
}

\graphicspath{{Figures/}}

\begin{document}
\title{UV/Vis Absorption Spectra from Short Quantum Circuits via a Dual-Measurement Scheme}

\newcommand{\ERL}{Department of Physics, Friedrich-Alexander Universit\"at Erlangen-N\"urnberg, Erlangen, Germany}
\newcommand{\MPL}{Max Planck Institute for the Science of Light, Staudtstraße~2, 91058 Erlangen, Germany}
\newcommand{\QUINT}{Quint Computing GmbH, Henkestr.~91, 91052 Erlangen, Germany}
\newcommand{\BASF}{BASF Digital Solutions GmbH, Pfalzgrafenstr.~1, 67061 Ludwigshafen, Germany}

\author{Ludwig Nützel }
\email{ludwig.nuetzel@fau.de}
\affiliation{\ERL}

\author{Nina Stockinger}
\affiliation{\ERL}

\author{Michael Kühn}
\affiliation{\BASF}

\author{Michael J. Hartmann }
\affiliation{\ERL}
\affiliation{\MPL}
\affiliation{\QUINT}

    \begin{abstract}
       {
        Accurate prediction of ultraviolet-visible absorption spectra is crucial for developing photocatalysts and light-harvesting materials, yet classical computational approaches fail to scale efficiently or maintain accuracy for strongly correlated molecular systems.
We introduce \ac{ATHENA}, a dual-measurement quantum algorithm that simultaneously determines both excitation energies and transition dipole moments required for constructing such spectra, reducing circuit depths by up to 2 orders of magnitude compared to phase estimation.
Our protocol separates the measurement of vertical excitation energies from those of transition dipole moments by time-evolving specific trial states.
First, we extract excitation energies and eigenbasis expansion coefficients through autocorrelation function measurements.
Second, we measure unitarily evolved dipole operator components using the same trial states to determine transition dipole moments that are scaled by eigenbasis expansion coefficients.
By combining amplitudes from both measurement channels, the a priori unknown expansion coefficients cancel out, isolating the transition dipole moments.
Classical simulations confirm the approach's viability by successfully reconstructing absorption spectra of azulene in active spaces up to 20 qubits.
The algorithm is thus a promising candidate for early fault-tolerant quantum computers, which can execute only a limited number of logical gates per circuit at sufficiently low logical error rates.

       }
    \end{abstract}

\acresetall

\maketitle

\section{Introduction\label{sec:introduction}}
Absorption spectra in the ultraviolet and visible range (UV/Vis) probe the electronic transitions of molecules and materials.
In practical applications, absorbing light in the visible range determines the color of dyes and pigments, while absorption in the near UV is targeted in designing UV absorbers that shield polymers, coatings and human skin from harmful radiation.
The excited states that are populated by absorption drive photoinitiators, photoredox catalysts and light-harvesting materials in solar cells ~\cite{guiglion2016modelling,jacquemin2009accurate,labat2012first}, and the same excited states control emission in luminescent materials such as those used in organic light-emitting diodes (OLEDs)~\cite{penfold2018theory}.
Computed UV/Vis spectra are used both to screen potential molecules before synthesis and to allow interpretation of measured spectra to identify specific electronic excitations.
The resulting microscopic understanding supports the rational design of novel compounds.
However, high computational accuracy is required.
At an absorption wavelength of 500 nm, an error of 0.1\,eV in the excitation energy shifts the absorption maximum by about 20\,nm, which is already a noticeable change in color.
Reliable intensities additionally require transition dipole moments, which are more sensitive to the quality of the wave function than excitation energies.

In industrial research, time-dependent density functional theory (TD-DFT) is the method of choice for computing UV/Vis spectra due to its computational efficiency~\cite{sarkar2021benchmarking}.
However, its accuracy differs across functionals and classes of excitations in ways that are difficult to predict~\cite{send2011assessing}.
In particular, its standard adiabatic form fails to capture excitations of double-excitation character~\cite{loos2019reference}, and it performs poorly for charge-transfer excitations~\cite{dreuw2003long,loos2021reference,mester2022charge}. 
Single-reference wave-function methods such as the approximate second-order coupled-cluster model (CC2)~\cite{christiansen1995second} and equation-of-motion coupled cluster with single and double excitations (EOM-CCSD)~\cite{stanton1993equation} offer a systematic path for improvement~\cite{loos2018mountaineering}, but they assume a ground state dominated by a single Slater determinant and excited states containing predominantly single excitations.
These assumptions break down for molecules with multireference character, which are often those where accurate spectra would be most valuable, such as transition-metal photosensitizers with near-degenerate $d$ orbitals, diradicaloid chromophores and extended $\pi$-systems with low-lying doubly excited states. 
Multireference methods are needed for such systems.
They treat a subset of chemically relevant orbitals, the active space, exactly, as in complete active space self-consistent field (CASSCF) theory.
The cost grows exponentially with the number of active orbitals, though, and has limited CASSCF applications to about 24 electrons in 24 orbitals~\cite{xu2026scalable}.
Approximate active-space techniques like density matrix renormalization group (DMRG)~\cite{schollwock2005density} and \ac{SCI}~\cite{huron1973iterative} push these limits further, to the ground state of 113 electrons in 76 orbitals~\cite{zhai2026classical}, but their cost rises quickly when many excited states must be described in a balanced way, as required for computing spectra.
State-averaged DMRG is a robust choice for tens of states, but at a given bond dimension its accuracy decreases as states are added~\cite{zhai2023block2}.
An SCI calculation for a $\pi$ system with 36 electrons in 36 orbitals, for instance, reached only 13 of the 25 targeted states before its variational space exceeded the available memory~\cite{braunscheidel2023generalization}.

Quantum computers, in contrast, represent the electronic wave function using a number of qubits that grows linearly with the number of orbitals, allowing for efficient time evolution.
Electronic structure problems are therefore among their most thoroughly investigated applications, and fault-tolerant quantum algorithms for ground-state energies have undergone detailed analysis~\cite{lee2021even,reiher2017elucidating}.
Whether and for which specific molecules they will outperform classical computers remains, however, debated.
Evidence suggesting a generic exponential advantage in ground state energy estimation has been questioned~\cite{lee2023evaluating,chan2024spiers}, while specific candidate problems have been proposed for quantum computers with 25 to 100 logical qubits~\cite{alexeev2025perspective}.

Beyond the ground-state energy, computing a spectrum demands both excited-state energies and transition dipole moments.
Various quantum algorithms targeting excited states have been developed within the framework of variational quantum eigensolvers~\cite{parrish2019quantum,ollitrault2020quantum,ibe2022calculating,ziems2024options}, several of which additionally provide transition dipole moments~\cite{parrish2019quantum,ibe2022calculating,ziems2024options}.
For fault-tolerant quantum computers, response-theoretic approaches have been devised that merge block encodings with phase estimation~\cite{kosugi2020linear,fomichev2024simulating, nishi2026logical}, eigenstate filtering~\cite{kharazi2025efficient} or quantum linear-system solvers~\cite{cai2020quantum}.
Related protocols similarly recover spectral information from real-time dynamics of prepared states~\cite{cortes2022fast,fomichev2024simulating,fomichev2025fast,wolf2025variational,chan2025algorithmic,flew2025any,granet2026spectral}.
In the conceptually simplest of these routes, the dipole operator is block-encoded and applied to the ground state, and repeated phase estimation rounds sample excitation energies, each weighted by a probability proportional to its squared transition dipole moment~\cite{nishi2026logical}.
Yet, both operations incur significant costs.
A block encoding applies the dipole operator only after post-selecting ancilla qubits, with the success probability declining with the normalization of the encoding~\cite{low2019hamiltonian}, and phase estimation achieves precision $\epsilon$ only with coherent evolution times scaling as $1/\epsilon$.

On early fault-tolerant quantum computers, however, circuit depth and consequently duration of coherent evolution are expected to be limited.
This constraint has spurred recent developments in techniques for determining energies from brief time-series data~\cite{ding2023even,ding2024quantum,stroschein2026ground}.
When a signal is primarily composed of one frequency component, least-squares fitting of that frequency achieves accuracies well beyond the inverse evolution time~\cite{ding2023even}, with the statistical uncertainty scaling inversely with the square root of the shot count.

In this work, we extend this approach from energies to absorption spectra.
We introduce \ac{ATHENA}, a novel dual-measurement protocol capable of determining both excitation energies and transition dipole moments using short quantum circuits that do not require a block encoding of the dipole operator.
The method's inputs are trial states for the excited states of interest, calculated classically through truncated \ac{SCI} wavefunctions, and the ground state, which we prepare by \ac{ASP}~\cite{nutzel2026ground,granet2025practicality,aspuru2005simulated}.
For each trial state, the quantum computer measures two distinct signals in Hadamard tests.
The first signal yields the energy $E_m$ of the target eigenstate together with its overlap coefficient $|c_{mm}|$ within the trial state.
The second signal, the matrix element of the time-evolved dipole operator evaluated between the trial state and the ground state, oscillates at the same frequency but has an amplitude equal to $|c_{mm}|$ multiplied by the transition dipole moment.
By dividing the extracted amplitude by $|c_{mm}|$ known from the first signal, the overlap cancels, revealing the true transition dipole moment.
Dipole operator measurements are carried out on the system register of the Hadamard test in the computational basis following an orbital rotation that diagonalizes the operator~\cite{faehrmann2025shadow,kivlichan2018quantum}, and each resulting signal is analyzed through single-tone fitting.

Since every transition is associated with its dedicated trial state, the proposed protocol additionally determines energies for dark transitions that would typically evade detection.
Furthermore, it can resolve spectral transitions that lie closer together than the conventional resolution limit imposed by signal constraints, provided their respective trial states remain orthogonal to each other's target eigenstates.
The evolution time then only has to be long enough so that the weight a trial state has on other eigenstates does not bias the fit beyond the required accuracy, while the precision is set by the number of shots.
The scheme thus replaces a single deep circuit by numerous shallower and independent ones, which early fault-tolerant quantum computers favor.

We evaluate the proposed protocol using azulene, a non-alternant aromatic hydrocarbon~\cite{murfin2021azulene,dunlop2023excited} known for exhibiting fluorescence from the second excited singlet state~\cite{beer1955anomalous}, in classical simulations of our algorithm for active spaces mapped to 8, 12, 16 and 20 qubits.
The simulations include shot noise, the Trotter error of time evolution and the ASP ground state, and every estimate is compared to the exact solution in the active space, i.e. the \ac{CASCI} solution.
By sampling signals up to a time of $T=22.79\,\mathrm{Ha}^{-1}$ with 5,000 shots allocated per circuit, all estimated vertical excitation energies and oscillator strengths lie within the desired accuracy targets, whereas the trial states by themselves would meet these targets for only 7 of the 40 transitions considered.
An error budget attributes the remaining deviations to shot noise, imperfections of the trial states, the Trotter error and ground state inaccuracies.
Moreover, we estimate the resources to run \ac{ATHENA} on early fault-tolerant machines and compare them to phase estimation.
Here, \ac{ATHENA} requires up to 2 orders of magnitude shallower circuits, at roughly the same total $T$-complexity.
Thus, we expect \ac{ATHENA} to be the method of choice when only a limited number of logical $T$-gates is viable.

\section{Algorithm\label{sec:algorithm}}
The primary goal of our method is to obtain UV/Vis absorption spectra from time-domain data generated by a quantum computer.
The systems of interest are described by an electronic structure Hamiltonian, which in second quantization takes the form
\begin{align}
    H = \sum_{ij}h_{ij} c_{i}^\dagger c_j + \frac{1}{2}\sum_{ijkl}V_{ijkl} c_i^\dagger c_j^\dagger  c_k c_l
\end{align}
where $c^\dagger,\,c$ are fermionic ladder operators, and $h_{ij}$ and $V_{ijkl}$ are one and two-body integrals, respectively.

To construct a UV/Vis absorption spectrum, we need to calculate both the vertical excitation energies $\Delta_j$ between the ground state $\ket{E_0}$ and the excited states $\ket{E_j}$ of the system Hamiltonian $H$,
\begin{align}
    \Delta_j = E_j - E_0,
\end{align}
along with the corresponding absorption intensities, commonly expressed as the oscillator strengths
\begin{align}
    f_j = \frac{2}{3}\Delta_j \sum_{p}|\bra{E_j}r_p\ket{E_0}|^2,
\end{align}
where $p\in \{x,y,z\}$ and $(r_x, r_y, r_z)^T$ is the position operator.
From now on, we will refer to vertical excitation energies as excitation energies.
We work in atomic units, $m_e = \hbar = 1$, with energies in Hartree and lengths in Bohr, which makes $f_j$ a dimensionless quantity.
Our targets are therefore the excitation energies $\Delta_j$ and the transition dipole moments $|\bra{E_j}r_p\ket{E_0}|$.
We first describe how \ac{ATHENA} generates two suitable time-domain signals (\autoref{subsec:athena}), followed by our method for extracting excitation energies and transition dipole moments from these signals (\autoref{subsec:extraction}).

\subsection{ATHENA: Dual-Measurement Scheme\label{subsec:athena}}
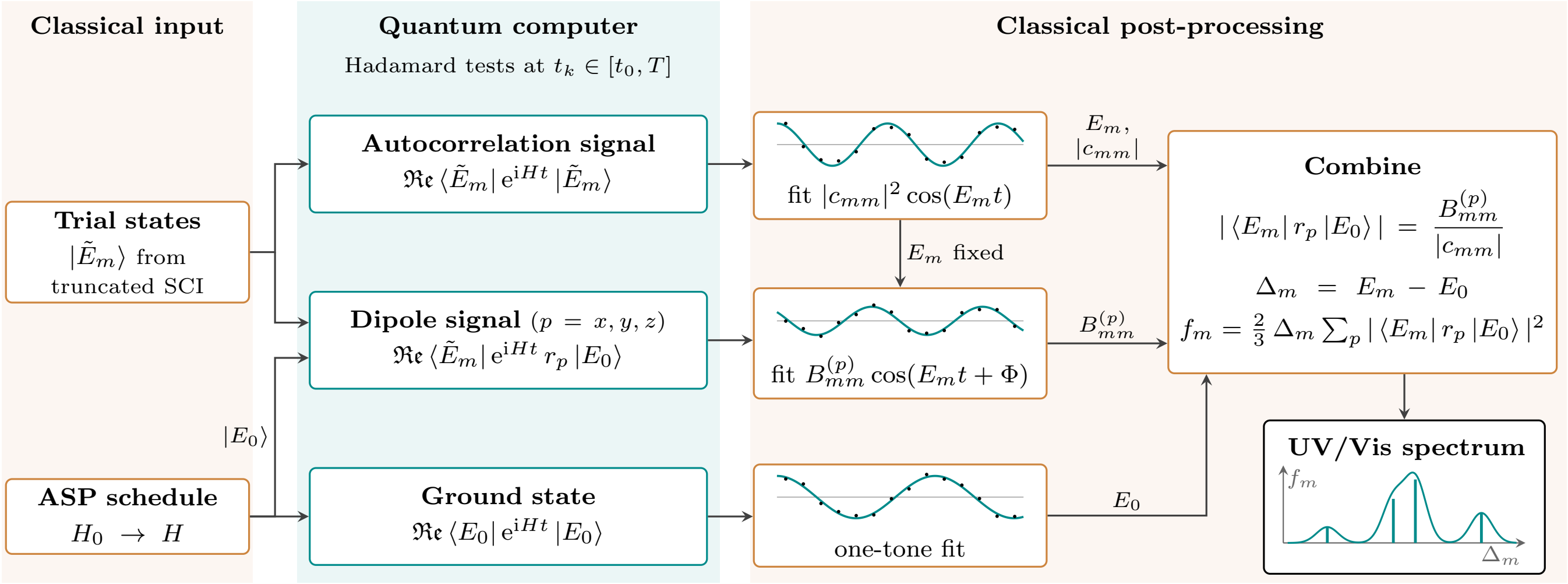
\begin{figure*}[ht!]
    \centering
    \definecolor{wfTeal}{HTML}{008B8B}
\definecolor{wfPeru}{HTML}{CD853F}
\begin{tikzpicture}[
    font=\footnotesize,
    >=stealth,
    box/.style={draw, rounded corners=2pt, fill=white, align=center, inner sep=3pt,
                line width=0.6pt},
    qbox/.style={box, draw=wfTeal, text width=4.3cm, minimum height=1.1cm},
    cbox/.style={box, draw=wfPeru},
    flow/.style={->, line width=0.6pt, draw=black!75},
    lab/.style={font=\scriptsize, inner sep=1.5pt, align=center},
    head/.style={font=\footnotesize\bfseries, align=center},
    sub/.style={font=\scriptsize, align=center},
]

\node[head] at (1.375, 1.55) {Classical input};
\node[head] at (5.70, 1.55) {Quantum computer};
\node[sub]  at (5.70, 1.10) {Hadamard tests at $t_k \in [t_0, T]$};
\node[head] at (13.10, 1.55) {Classical post-processing};

\node[cbox, text width=2.55cm] (sci) at (1.375, -1.0)
    {\textbf{Trial states}\\[2pt]
     $\ket{\tilde E_m}$ {\scriptsize from truncated SCI}};
\node[cbox, text width=2.55cm] (asp) at (1.375, -4.0)
    {\textbf{ASP schedule}\\[2pt]
     $H_0 \to H$};

\node[qbox] (qa) at (5.70, 0)
    {\textbf{Autocorrelation signal}\\[2pt]
     $\Re\bra{\tilde E_m}\mathrm{e}^{\imag Ht}\ket{\tilde E_m}$};
\node[qbox] (qb) at (5.70, -2.0)
    {\textbf{Dipole signal} {\scriptsize ($p = x, y, z$)}\\[2pt]
     $\Re\bra{\tilde E_m}\mathrm{e}^{\imag Ht}\, r_p\ket{E_0}$};
\node[qbox] (qg) at (5.70, -4.0)
    {\textbf{Ground state}\\[2pt]
     $\Re\bra{E_0}\mathrm{e}^{\imag Ht}\ket{E_0}$};

\begin{scope}[shift={(8.75, 0.22)}]
    \draw[black!35, line width=0.3pt] (0, 0) -- (2.8, 0);
    \draw[wfTeal, line width=0.7pt, domain=0:2.8, samples=100, smooth]
        plot (\x, {0.24*cos(deg(5.0*\x))});
    \foreach \x/\e in {0.1/0.03, 0.3/-0.04, 0.5/0.02, 0.7/0.04, 0.9/-0.03, 1.1/0.01,
                       1.3/-0.04, 1.5/0.03, 1.7/-0.02, 1.9/0.04, 2.1/-0.03, 2.3/0.02,
                       2.5/-0.04, 2.7/0.03}
        \fill (\x, {0.24*cos(deg(5.0*\x)) + \e}) circle (0.55pt);
\end{scope}
\coordinate (pa1) at (8.70, 0.52);
\coordinate (pa2) at (11.60, -0.08);
\node[text width=3.1cm, align=center, inner sep=1pt] (fat) at (10.15, -0.36) {fit $|c_{mm}|^2\cos(E_m t)$};

\begin{scope}[shift={(8.75, -1.78)}]
    \draw[black!35, line width=0.3pt] (0, 0) -- (2.8, 0);
    \draw[wfTeal, line width=0.7pt, domain=0:2.8, samples=100, smooth]
        plot (\x, {0.16*cos(deg(5.0*\x + 0.9))});
    \foreach \x/\e in {0.1/-0.03, 0.3/0.03, 0.5/-0.02, 0.7/0.03, 0.9/-0.03, 1.1/0.02,
                       1.3/0.03, 1.5/-0.03, 1.7/0.02, 1.9/-0.02, 2.1/0.03, 2.3/-0.03,
                       2.5/0.02, 2.7/-0.02}
        \fill (\x, {0.16*cos(deg(5.0*\x + 0.9)) + \e}) circle (0.55pt);
\end{scope}
\coordinate (pb1) at (8.70, -1.48);
\coordinate (pb2) at (11.60, -2.08);
\node[text width=3.1cm, align=center, inner sep=1pt] (fbt) at (10.15, -2.36) {fit $B^{(p)}_{mm}\cos(E_m t + \Phi)$};

\begin{scope}[shift={(8.75, -3.78)}]
    \draw[black!35, line width=0.3pt] (0, 0) -- (2.8, 0);
    \draw[wfTeal, line width=0.7pt, domain=0:2.8, samples=100, smooth]
        plot (\x, {0.24*cos(deg(3.5*\x))});
    \foreach \x/\e in {0.1/-0.02, 0.3/0.03, 0.5/-0.03, 0.7/0.02, 0.9/0.03, 1.1/-0.02,
                       1.3/0.02, 1.5/-0.03, 1.7/0.03, 1.9/-0.02, 2.1/0.02, 2.3/0.03,
                       2.5/-0.03, 2.7/0.02}
        \fill (\x, {0.24*cos(deg(3.5*\x)) + \e}) circle (0.55pt);
\end{scope}
\coordinate (pg1) at (8.70, -3.48);
\coordinate (pg2) at (11.60, -4.08);
\node[text width=3.1cm, align=center, inner sep=1pt] (fgt) at (10.15, -4.36) {one-tone fit};

\node[cbox, text width=4.2cm, minimum height=2.75cm] (comb) at (15.40, -1.0)
    {\textbf{Combine}\\[4pt]
     $|\bra{E_m} r_p\ket{E_0}| = \displaystyle\frac{B^{(p)}_{mm}}{|c_{mm}|}$\\[5pt]
     $\Delta_m = E_m - E_0$\\[4pt]
     $f_m = \tfrac{2}{3}\,\Delta_m \sum_p |\bra{E_m} r_p\ket{E_0}|^2$};

\node[font=\footnotesize\bfseries, anchor=north] (spect) at (15.90, -2.98) {UV/Vis spectrum};
\begin{scope}[shift={(14.50, -4.30)}]
    \draw[->, black!60, line width=0.4pt] (0, 0) -- (2.75, 0)
        node[below left, lab, inner sep=1pt] {$\Delta_m$};
    \draw[->, black!60, line width=0.4pt] (0, 0) -- (0, 0.88)
        node[below right, lab, inner sep=1pt] {$f_m$};
    \foreach \x/\h in {0.5/0.18, 1.25/0.5, 1.5/0.72, 2.25/0.34}
        \draw[wfTeal, line width=0.9pt] (\x, 0) -- (\x, \h);
    \draw[wfTeal, line width=0.6pt, domain=0.05:2.65, samples=120, smooth]
        plot (\x, {0.18*exp(-((\x-0.5)^2)/0.03) + 0.5*exp(-((\x-1.25)^2)/0.03)
                   + 0.72*exp(-((\x-1.5)^2)/0.03) + 0.34*exp(-((\x-2.25)^2)/0.03)});
\end{scope}
\coordinate (sp1) at (14.35, -4.58);
\coordinate (sp2) at (17.40, -3.40);

\begin{scope}[on background layer]
    \fill[wfPeru!7]  (-0.05, 1.85) rectangle (2.80, -4.75);
    \fill[wfTeal!8]  ( 3.30, 1.85) rectangle (8.10, -4.75);
    \fill[wfPeru!7]  ( 8.45, 1.85) rectangle (17.72, -4.75);
    \node[cbox, fit=(pa1)(pa2)(fat), inner sep=2pt] (fa) {};
    \node[cbox, fit=(pb1)(pb2)(fbt), inner sep=2pt] (fb) {};
    \node[cbox, fit=(pg1)(pg2)(fgt), inner sep=2pt] (fg) {};
    \node[box, fit=(spect)(sp1)(sp2), inner sep=2pt] (spec) {};
\end{scope}

\draw[flow] (sci.east) -- (3.05, -1.0) |- (qa.west);
\draw[flow] (3.05, -1.0) |- ([yshift=2mm]qb.west);
\draw[flow] (asp.east) -- (qg.west);
\draw[flow] (asp.east) -- (3.05, -4.0) |- ([yshift=-2mm]qb.west);
\node[lab, left] at (3.05, -3.1) {$\ket{E_0}$};

\draw[flow] (qa.east) -- (qa.east -| fa.west);
\draw[flow] (qb.east) -- (qb.east -| fb.west);
\draw[flow] (qg.east) -- (qg.east -| fg.west);

\draw[flow] (fa.south) -- (fb.north) node[midway, right, lab] {$E_m$ fixed};
\draw[flow] (fa.east) -- (fa.east -| comb.west)
    node[midway, above, lab] {$E_m$,\\ $|c_{mm}|$};
\draw[flow] (fb.east) -- (fb.east -| comb.west)
    node[midway, above, lab] {$B^{(p)}_{mm}$};
\draw[flow] (fg.east) -| ($(comb.south west)!0.10!(comb.south east)$)
    node[pos=0.25, above, lab] {$E_0$};
\draw[flow] (comb.south -| spec.north) -- (spec.north);
\end{tikzpicture}
    \caption{\label{fig:workflow}\textbf{Workflow of \ac{ATHENA}.}
    For each trial state $\ket{\tilde E_m}$, calculated classically by truncating selected configuration interaction (SCI) states, the quantum computer measures two signals via Hadamard tests: the autocorrelation signal and, for each dipole component $r_p$, the dipole signal.
    The ground state is first prepared using adiabatic state preparation (ASP).
    A single-frequency fit to the autocorrelation signal yields both the energy $E_m$ and the weight $|c_{mm}|^2$.
    Once $E_m$ is fixed, a linear fit to the dipole signal gives the amplitude $B^{(p)}_{mm}$ of the dipole signal.
    The ratio $B^{(p)}_{mm}/|c_{mm}|$ cancels the unknown overlap $|c_{mm}|$ and isolates the transition dipole moment.
    Together with the ground-state energy $E_0$, also extracted from the autocorrelation function of the ASP state, this allows calculation of both the excitation energy $\Delta_m$ and the oscillator strength $f_m$ (with $m_e = \hbar = 1$) for every transition.}
\end{figure*}

We propose \ac{ATHENA}, a dual-measurement scheme that decouples the computation of excitation energies from the calculation of transition dipole moments.
The latter appear in the matrix element connecting a trial state $\ket{\psi} = \sum_j c_j\ket{E_j}$ to the ground state via the time-evolved dipole operator,
\begin{align}
    \bra{\psi}\mathrm{e}^{\imag Ht}\,r_p\ket{E_0} = \sum_j c_j^*\,\mathrm{e}^{\imag E_j t}\bra{E_j}r_p\ket{E_0}.
\end{align}
This dipole signal exhibits oscillations at the eigenenergies $E_j$ with amplitudes $|c_j|\cdot|\bra{E_j}r_p\ket{E_0}|$, in which the transition dipole moments are scaled by the unknown overlaps $|c_j|$.
\ac{ATHENA} therefore additionally measures the autocorrelation function of the same state, which has amplitudes $|c_j|^2$.
By dividing out these overlaps, we recover the transition dipole moments.
To minimize evolution times, we prepare trial states that approximate the target eigenstates, such that each signal is dominated by a single frequency component.
The overall procedure is outlined in \autoref{fig:workflow}, with each step explained below.

We construct trial states $\ket{\psi_m}\equiv \ket{\tilde{E}_m}$ using classical \ac{SCI} methods (see Appendix~\ref{app:sci} for details).
These serve as approximate representations of the lowest-energy eigenstates $\ket{E_m}$, with each state having some finite overlap with its target.
We prepare one trial state per target transition and expand it in the eigenbasis of $H$,
\begin{align}
    \ket{\tilde{E}_m} = \sum_l c_{ml}\ket{E_l}.
\end{align}
Since $\ket{\tilde E_m}$ approximates $\ket{E_m}$, the coefficient $c_{mm}$ dominates.

\subsubsection{Autocorrelation Signal: Energies and Overlaps}
In the first step of the protocol, we evaluate the real part of each trial state's autocorrelation function,
\begin{align}
    \tilde{s}_m(t) &= \mathfrak{Re}\bra{\tilde{E}_m}\mathrm{e}^{\imag H t} \ket{\tilde{E}_m}\\
    &= \mathfrak{Re}\sum_{j}\bra{\tilde{E}_m}\mathrm{e}^{\imag E_j t}c_{mj} \ket{E_j}\\
    &= \mathfrak{Re}\sum_{j} |c_{mj}|^2 \mathrm{e}^{\imag E_j t}, \label{eq:signal_A}
\end{align}
which we refer to as the autocorrelation signal.
It is the real part of the expectation value of the unitary time evolution operator $\mathrm{e}^{\imag Ht}$ and is acquired using a standard Hadamard test.
The key advantage is that any eigenstate with non-zero overlap $|c_{mj}|$ will appear in the frequency spectrum.
This includes dark states, i.e., transitions that have negligible transition dipole moments, $\bra{E_j}r_p\ket{E_0}\approx 0$, and therefore do not appear in conventional absorption spectra.
In principle, all parameters $|c_{mj}|^2$ and $E_j$ can be obtained by fitting a model function to the time-domain signal. In practice, however, we fit only the dominant tone to obtain the approximate energy $E_m$ and the coefficient $|c_{mm}|$ for each eigenstate.

\subsubsection{Dipole Signal: Transition Dipole Moments}
In the second step, we measure the dipole signal using the same trial states $\ket{\tilde{E}_m}$, which yields
\begin{align}
    s_m^{(p)}(t) &= \mathfrak{Re} \bra{\Tilde{E}_m} \mathrm{e}^{\imag H t}\, r_p\, \ket{E_0} \nonumber \\
    &= \mathfrak{Re} \sum_j c_{mj}^* \mathrm{e}^{\imag E_j t} \bra{E_j} r_p \ket{E_0}\nonumber\\
    &= \mathfrak{Re} \sum_j |c_{mj}| \mathrm{e}^{\imag (E_j t + \Phi_{mj}^{(p)})} |\bra{E_j} r_p \ket{E_0}|\nonumber \\
    &\equiv \mathfrak{Re} \sum_j B_{mj}^{(p)} \mathrm{e}^{\imag (E_j t + \Phi_{mj}^{(p)})}. \label{eq:signal_B}
\end{align}
A detailed explanation of how this signal is obtained via computational basis measurements without requiring a block encoding of the position operator is described in Appendix~\ref{app:garbage_state}.
Because the frequencies $E_j$ have already been determined in the autocorrelation signal, this step only requires estimating the real-valued amplitudes $B_{mj}^{(p)} \in \mathbb{R}$ and phases $\Phi_{mj}^{(p)} \in \mathbb{R}$.
By fixing the frequencies beforehand, the dipole signal fit becomes a linear least-squares problem, see \autoref{subsec:amplitude_only_fit}, ensuring that both measurements probe the same spectral tones.

\subsubsection{Cancellation of State Overlaps}
The measured amplitude $B_{mj}^{(p)}$ contains information about the transition dipole moment $|\bra{E_j}r\ket{E_0}|$, but it is scaled by an unknown overlap factor $|c_{mj}|$.
By using data from both signals, we can eliminate this factor,
\begin{align}
    \frac{B_{mj}^{(p)}}{|c_{mj}|} = \frac{|c_{mj}|\cdot |\bra{E_j}r_p\ket{E_0}|}{|c_{mj}|} = |\bra{E_j}r_p\ket{E_0}|.
\end{align}
Following the approach described in \autoref{subsec:amplitude_and_frequency_fit}, we determine energies and oscillator strengths by focusing solely on the strongest signal component for each trial state.
This means we work with a single ratio per state-dipole combination, i.e. $(B_{mm}^{(p)})/|c_{mm}|$, which also guards against numerical instabilities that arise from dividing by very small numbers.
With this simplification, the oscillator strength $f_m$ for transition $m$ then follows as
\begin{align}
    f_m = \frac{2}{3}\Delta_m \sum_p \lp \frac{B_{mm}^{(p)}}{|c_{mm}|}\rp^2.
\end{align}

\subsubsection{Ground State and $E_0$ Read-out}
To determine the excitation energies $\Delta_j$ we also need to measure the ground state energy $E_0^\mathrm{est}$, which we again obtain through the autocorrelation function.
Although the algorithm does not strictly rely on it, we adopt the practical assumption throughout this work that the ground state can be prepared to high precision, e.g. via adiabatic state preparation.
This is a reasonable assumption given that ground state preparation is fundamental to many algorithms and has been extensively investigated in recent years~\cite{lee2023evaluating,bauer2020quantum,mcardle2020quantum,marti2025efficient}.
The measured ground-state energy $E_0^\mathrm{est}$ then sets the reference frame $H - E_0^\mathrm{est}$ in which both signals are evolved, ensuring they oscillate at the excitation energies.
Since the excitation energies are much smaller than the absolute energies, the Nyquist limit $\pi/\delta t$ can be lowered, allowing for a coarser time grid while still resolving the frequencies unambiguously.

\subsection{Extraction of Frequencies and Amplitudes\label{subsec:extraction}}
The quantum computer produces time-domain signals $\Tilde{s}_m(t)$ and $s_m^{(p)}(t)$ that consist of discrete sums of oscillating exponentials, overlaid with finite sampling noise.
Several approaches exist for extracting the excitation energies $\Delta_j$ along with the amplitudes $|c_{mj}|^2$ and $B_{mj}^{(p)}$.
To obtain the energy $E_m$ and its amplitude $|c_{mm}|^2$, we fit a single-frequency model to the autocorrelation signal.
With $E_m$ fixed, we solve the linear least-squares problem provided by the dipole signal to extract $B_{mm}^{(p)}$.
While a discrete Fourier transform is the simplest option to determine these quantities, it suffers from well-known drawbacks, most notably resolution limited by the inverse of the time window length.
A more effective approach is to perform least-squares optimization to fit a model function directly to the measured signal, following the methodology of Ref.~\cite{wolf2025variational}.

\subsection{Amplitude and Frequency Fit\label{subsec:amplitude_and_frequency_fit}}
The first step is to extract the frequency components $E_j$, where each component contributes with amplitude $|c_{mj}|^2$ to $\Tilde{s}_m(t)$, cf.~\autoref{eq:signal_A}.
In the Fourier transform of a signal observed over a window of length $L$, two frequencies $E_j$ and $E_{j^\prime}$ appear as a single peak when their separation satisfies $|E_j - E_{j^\prime}|\lesssim 2\pi/L$, known as the Rayleigh limit.
While a two-tone fit can still resolve them, this requires a signal-to-noise ratio that scales inversely as the fourth power of their distance~\cite{shahram2005resolvability}.
Since $\Tilde{s}_m(t)$ is even in $t$, all frequency components have zero phase (cf.~\autoref{eq:signal_A}).
We therefore fit using cosines of zero phase, meaning that samples collected on $[t_0,T]$ effectively represent the even signal defined over $[-T,-t_0]\cup[t_0, T]$.
When $t_0 \ll T$, the missing interval $[-t_0, t_0]$ is negligible, so this covers nearly the full window $[-T, T]$ of length $L \approx 2T$.
The resolution limit of $\Tilde{s}_m(t)$ is therefore roughly $\pi/T$.
Below the resolution limit, two frequencies are identified as a single intermediate tone.
For signals containing closely spaced energy components, achieving sufficient resolution may demand prohibitively large observation times $T$.
Trial states that closely approximate the Hamiltonian's excited states have one dominant frequency component, alongside small contributions from other frequencies.
A fit with one tone per component would resolve the components from eigenstates separated by more than $\pi/T$ as distinct tones, which then would not bias the fitted dominant frequency.
Components within $\pi/T$, in contrast, cannot be separated from the dominant tone and instead shift its fitted frequency and amplitude proportionally to their weight.
Since we fit only the dominant tone, the distant components are not part of the model either and bias the fit as well.
Their bias is also proportional to their weight, but decreases beyond $\pi/T$ due to partial cancellation and is not proportional to their distance from the target.
Wherever a component of weight $w$ lies, it thus shifts the fitted frequency by at most $w\pi/T$.
A trial state therefore has to keep this near weight, and to a lesser extent its weight on all other eigenstates, small enough for the resulting bias to stay below the accuracy target.
This is why we require good approximations to excited states as input states.
In this scenario we found that fitting one frequency and amplitude component to the signal works best, treating other contributing signals as perturbations on top of that.

The signal is fitted by minimizing weighted squared residuals, where weights are the inverse of the empirical shot noise $\sigma_m(t_k)$ measured at each point in time $t_k$.
We apply a floor of $10^{-2}$ to $\sigma_m(t_k)$ when $\Tilde{s}_m(t)\approx \pm 1$, since shot noise would otherwise approach zero there.
A benefit of the trial states is that we can classically compute an estimate for each dominant tone, $\Tilde{E}_m = \bra{\Tilde{E}_m} H \ket{\Tilde{E}_m}$, which we use to initialize the model parameters.
If trial states are prepared with a different method, e.g. via adiabatic state preparation, dominant tones can be approximated by identifying peaks in the signal's Fourier spectrum.

\subsection{Amplitude-Only Fit\label{subsec:amplitude_only_fit}}
After determining $E_m$ and $|c_{mm}|^2$ from the earlier signal $\Tilde{s}_m(t)$, we now analyze the second signal $s_m^{(p)}(t)$ (see \autoref{eq:signal_B}) that encodes the transition dipole moment.
This signal is also produced using the same trial states as before.
The frequency component of interest is therefore again the one at $E_m$, but now with amplitude $B_{mm}^{(p)} = |c_{mm}|\cdot |\bra{E_m} r_p \ket{E_0}|$.
We approximate the expression in \autoref{eq:signal_B} as a single tone and apply trigonometric identities to express it in linear form,
\begin{align*}
    s_m^{(p)}(t) &\approx B_{mm}^{(p)} \cos\lp E_m t + \Phi_{mm}^{(p)} \rp\\
    &= a \cos\lp E_m t \rp - b \sin\lp E_m t \rp, \label{eq:fit_B}
\end{align*}
where $a = B_{mm}^{(p)}\cos\Phi_{mm}^{(p)}$ and $b = B_{mm}^{(p)}\sin\Phi_{mm}^{(p)}$, with $E_m$ fixed to the value from the previous step.
The parameters $a$ and $b$ then follow from a weighted linear least-squares fit and yield the amplitude $(B_{mm}^{(p)})^2 = a^2 + b^2$.
Due to the linearity of the problem, the solution is unique (below the Nyquist limit) with no risk of converging to local minima.
Unlike the autocorrelation signal, the dipole signal is not even in time, so its samples cover only the window $[t_0, T]$, giving a resolution limit of $2\pi/(T - t_0)$ instead of $\pi/T$.
Since the frequency is already fixed by the autocorrelation signal, this limit matters only through the weight of nearby tones that the single-tone model absorbs into the amplitude.
Components beyond $2\pi/(T-t_0)$ bias the amplitude as well, since the single-frequency model does not contain them, but only by a fraction of their own amplitude.

\subsection{Competing Methods\label{sec:competing}}
Quantum methods have been developed for computing properties like transition dipole moments, excitation energies, and other response characteristics using various approaches.
These include variational techniques~\cite{parrish2019quantum,ibe2022calculating,huang2022variational,motta2023quantum,ziems2024options}, quantum subspace or Krylov-based schemes~\cite{cortes2022fast,motta2023quantum,santini2025classically}, fault-tolerant protocols leveraging block encodings and phase estimation~\cite{kosugi2020linear,cai2020quantum,fomichev2024simulating,baker2024simulating,kharazi2025efficient,zhou2025quantum}, and time-domain signal processing via Fourier transforms~\cite{fomichev2024simulating,fomichev2025fast,flew2025any,kharazi2026quantum}.
\ac{ATHENA} takes a fundamentally different path.
Unlike prior methods, it does not depend on constructing a variational wavefunction, encoding operators like $H$ or $r$ into block structures, performing measurements within a Krylov subspace, or relying on precomputed classical ground states.
Instead, \ac{ATHENA} targets individual transitions, including dark ones, with an evolution time that is determined by the trial states.
Two questions must then be addressed: whether a comparable classical algorithm could reproduce the same results, and whether another quantum approach would outperform it in efficiency.

\subsubsection{Classical algorithms}
To properly assess competing classical methods we distinguish between exact and approximate methods.
The classical counterpart to our algorithm evaluates matrix elements of $\mathrm{e}^{\imag Ht}$ between states that are sparse in the Slater determinant basis.
The same trial states $|\tilde E_m\rangle$ are propagated classically, and the same frequency-extraction post-processing is applied.

\paragraph{Exact classical limits.}
Exact propagation techniques, implemented via Krylov~\cite{park1986unitary} or Chebyshev methods~\cite{tal1984accurate}, advance by repeatedly applying the Hamiltonian operator $H$ to configuration interaction (CI) vectors.
Although this approach improves memory efficiency from $\mathcal{O}(\mathrm{dim}^2)$ in full diagonalization down to $\mathcal{O}(\mathrm{dim})$, it inevitably hits a memory wall.
On today's most powerful exascale supercomputers, simulating a full quantum state-vector has been limited to at most 50 qubits, and this required compressing every amplitude from 16 to just 2 bytes~\cite{de2026universal}.
That 50-qubit system contains $2^{50}\approx 1.1\times10^{15}$ amplitudes, about two thirds of the CI space required for simulating 28 electrons in 28 spatial orbitals~\cite{note_ci_memory}.
Exact propagation, however, works in double precision.
Simulating just five CI vectors of 25 electrons in 25 spatial orbitals already demands memory comparable to the entire 50-qubit simulation~\cite{note_ci_memory}.
Accounting for more vectors that must be held in memory simultaneously during the time evolution, we expect exact classical propagation to quickly become intractable beyond this number.

\paragraph{Approximate classical methods.}
For larger-sized systems, classical methods typically employ tensor network approaches like matrix product states (MPS) and time-dependent DMRG.
When evolving an initial trial state on a classical computer, the relative phases between different eigenstate contributions shift over time.
To faithfully capture these interference effects, the bond dimension is bounded from above by $\sum_j \chi_j$, and at generic points in time $t$ the bond dimension is required to be at least the largest individual $\chi_j$, where $\chi_j$ denotes the minimum bond dimension needed to represent the true eigenstate $\ket{E_j}$.
The fundamental classical limitation is therefore not dynamical, but rather how well quantum states can be approximated statically.
These methods work well for nearly one-dimensional systems, but for 2D or 3D materials like strongly correlated transition-metal clusters, the required bond dimension grows exponentially with the size of the entangling boundary, i.e., the number of strongly interacting orbital pairs that a DMRG wire cut separates~\cite{stoudenmire2012studying}.

Concretely, for strongly correlated iron clusters the largest classical simulation to chemical accuracy solved a 76-orbital active space, and only by combining DMRG at bond dimension $D=1.8\times10^{4}$ with extrapolation and coupled-cluster cross-validation, at a cost of $2.8\times10^{6}$ CPU core-hours~\cite{zhai2026classical}.
Given that $\chi_j$ scales exponentially in the entangling boundary, and that this result relies on system-specific insight rather than a general black-box approach, we do not expect classical computers to achieve substantial scaling beyond such active spaces for strongly correlated, non-1D molecules.

\subsubsection{Quantum algorithms}

The same spectroscopic quantities can be obtained through a more straightforward quantum algorithm based on block encoding the dipole operator, combined with phase estimation or eigenstate filtering (see e.g. Refs.~\cite{kosugi2020linear,kharazi2025efficient,nishi2026logical}).
In that scheme, one first prepares the exact ground state of the system, applies the non-unitary dipole operator $r$ using \ac{LCU}, and then extracts energy eigenvalues via quantum phase estimation (QPE) or quantum signal processing by reading out the ancilla register.
The likelihood of sampling a particular energy $E_j$ is proportional to the square of the corresponding transition dipole moment.

Although this approach relies on standard quantum computing techniques, making it conceptually elegant, it needs a significant resource overhead against \ac{ATHENA} in two main respects.

\paragraph{Circuit depth.}
QPE can estimate energies with precision $\epsilon$ at Heisenberg-limited cost $\mathcal{O}(\epsilon^{-1})$, but this requires coherent time evolution up to $T_{\max}\sim 2\pi/\epsilon$.
To avoid these long evolution times, we instead model each autocorrelation signal by a single frequency component, cf.~\autoref{subsec:amplitude_and_frequency_fit}, similar to a single-stage \ac{QCELS} energy estimation fit~\cite{ding2023even}.
In this regime the statistical uncertainty scales as $\sigma_\Delta\gtrsim 1/(T\sqrt{N_{\mathrm{shots,tot}}})$~\cite{giovannetti2006quantum,ding2023even} rather than being limited by the Rayleigh criterion $\pi/T$, where $N_{\mathrm{shots,tot}}$ is the total number of shots per signal.
This allows $T_{\max}$ to be set according to the hardware capabilities, with higher precision achieved by collecting more shots.
The circuit depths therefore do not grow with $1/\epsilon$. Instead, one uses an increased number of shots, making the overall cost $\mathcal{O}(\epsilon^{-2})$.
This analysis considers only shot noise.
Since trial states are not perfect eigenstates, weaker frequency components appear in each signal.
These components bias the single-tone fit, most strongly those closer to the target than the resolution limit, as explained in \autoref{subsec:amplitude_and_frequency_fit}.
While increasing the time window or improving the trial state reduces this bias, additional shots cannot eliminate it.
Therefore, $T_{\max}$ is not necessarily determined by the target precision $\epsilon$, but by how much spectral weight from the trial state lies on other eigenstates, in particular near each target frequency.
As long as the trial states keep this window short, we achieve higher precision through repeated sampling rather than deeper circuits.
We thus trade one deep coherent evolution for many short, independent circuits, which suits early fault-tolerant hardware.

\paragraph{Block-encoding overhead.}
Block-encoding the dipole operator comes with a normalization penalty.
When using a block encoding, the scaled operator $r_p/\lambda$ is only applied upon post-selecting the ancilla qubits, where $\lambda\geq\|r_p\|$ is the 1-norm of the \ac{LCU} coefficients.
This means that the method succeeds with probability $\|r_p|E_0\rangle\|^2/\lambda^2$.
To increase the success probability to constant order $\mathcal{O}(1)$ requires $\mathcal{O}(\lambda/\|r_p|E_0\rangle\|)$ iterations of amplitude amplification, and each iteration requires repeating the ground-state preparation.
Alternatively, using post-selection directly scales up the shot count by a factor of $\mathcal{O}(\lambda^2/\|r_p|E_0\rangle\|^2)$.
Our method instead treats $r_p$ as a direct observable measured on the garbage state of the Hadamard test~\cite{faehrmann2025shadow}.
While the variance per shot is bounded by $\|r_p\|^2\leq\lambda^2$, meaning that operator norm penalties are still present, we avoid the additional overheads of block-encoding, post-selection and amplitude amplification by repeatedly sampling the same short circuit.

\section{Results\label{sec:results}}
We present results of \ac{ATHENA} applied to azulene.
Azulene serves as the parent structure of natural derivatives such as guaiazulene and chamazulene, which are used as colorants and anti-inflammatory agents in cosmetics and pharmaceuticals~\cite{bakun2021vitro}.
Moreover, its core is increasingly used in optoelectronic materials~\cite{huang2020azulene} and fluorescent probes and sensors~\cite{murfin2021azulene}.
The utility of azulene across all these applications rests on its absorption spectrum, with the lowest excitations being of $\pi$-$\pi^*$ character.
For our calculations, we use active spaces that can be mapped to 8, 12, 16 and 20 qubits.
All results are generated by classical simulations of the quantum algorithm, including finite measurement shot noise.
We benchmark our results against the energies and transition dipole moments obtained from exactly diagonalizing the active-space Hamiltonian.
The protocol parameters remain fixed across system sizes, with only the trial-state truncation threshold, \ac{ASP} sweep duration, and sampling rate for reading out $E_0$ adapted as detailed later.
We first outline the setup and input states, then show the reconstructed spectra, quantify the accuracy of every transition, attribute the remaining discrepancies to their sources and report the run's quantum resource costs.
We close by comparing fault-tolerant circuit estimates of our scheme against the circuit estimates for a related \ac{iQPE} protocol.

\subsection{Setup}
The Hamiltonian for azulene is constructed in the STO-3G basis, restricted to $(n_e, n_o) = (4,4),\ (6,6),\ (8,8),$ and $(10,10)$ active spaces based on restricted Hartree-Fock orbitals, mapped to a qubit Hamiltonian via the Jordan-Wigner transformation.
The first three active spaces consist of the frontier orbitals around the highest occupied and lowest unoccupied molecular orbital.
For the largest instance with a $(10,10)$ active space, this frontier window would contain a $\sigma$ orbital.
Rather than including the $\sigma$ orbital along with the $\pi$ orbitals, we instead take all ten $\pi$ orbitals of the molecule.
Our calculations use an experimental equilibrium molecular geometry obtained from microwave spectroscopy data, see Refs.~\cite{huber2005structure,johnson2022nist}.
Since all active space orbitals are $\pi$ orbitals, the dipole operator's out-of-plane component vanishes and the corresponding signal is therefore only recorded for the two in-plane components.
We target the ten lowest excited singlet states by preparing a trial state for each one ($M=10$).
Their excitation energies span from $4.16$ to $12.91$\,eV at 8 qubits and from $2.03$ to $8.40$\,eV at 20 qubits.
Some of these transitions lie above azulene's first ionization energy and are therefore not strictly UV/Vis transitions.
However, since our primary goal is benchmarking the algorithm rather than reproducing experimental spectra, these higher-energy transitions do not affect our analysis or result interpretation.

\begin{table}[ht!]
\centering
\caption{\label{tab:hyperparameters}\textbf{Settings of \ac{ATHENA}}. Where a setting differs between system sizes, the values are listed for 8 / 12 / 16 / 20 qubits. Times in $\mathrm{Ha}^{-1}$.
}
\newcolumntype{P}[1]{>{\begin{minipage}[c]{#1}\raggedright\arraybackslash\strut}l<{\strut\end{minipage}}}
\begin{tabular*}{\linewidth}{@{\extracolsep{\fill}}P{0.52\linewidth}P{0.40\linewidth}@{}}
\toprule
Setting & Value \\
\midrule
Trial states $M$ & 10 \\
\addlinespace[3pt]
Trial state truncation threshold $\varepsilon$ & 0.07 / 0.07 / 0.01 / 0.01 \\
\addlinespace[3pt]
Measurement window $[t_0, T]$ (both signals) & $[0, 22.79]$ \\
\addlinespace[3pt]
Sampling interval $\delta t$ & 5.70 \\
\addlinespace[3pt]
Shots per circuit & 5,000 \\
\addlinespace[3pt]
Trotter step cap $\tau_\mathrm{max}$ & 0.2 \\
\addlinespace[3pt]
ASP sweep time $T_\mathrm{ASP}$ & 10 / 13 / 28 / 35 \\
\addlinespace[3pt]
$E_0$ read-out window& $[\delta t, 20]$\\
\addlinespace[3pt]
$E_0$ read-out sampling interval $\delta t$ & 1 / $\frac{1}{3}$ / $\frac{1}{7}$ / $\frac{1}{13}$\\
\addlinespace[3pt]
Total shots per system size & $8.00\times 10^5$ / $1.00\times 10^6$ / $1.40\times 10^6$ / $2.00\times 10^6$ \\
\bottomrule
\end{tabular*}
\end{table}

The protocol settings are provided in \autoref{tab:hyperparameters}.
Signal measurements occur at discrete time points $t=0, 5.70, 11.40, 17.09$ and $22.79$\,Ha$^{-1}$, with a time interval of $\delta t = 5.70\,\mathrm{Ha^{-1}}$.
Each measurement takes 5,000 single-shot measurements per time point for each signal.
For the autocorrelation analysis, the $t=0$ point is excluded since $\Tilde{s}_m(0) = 1$ holds universally across trial states, and keeping it would artificially bias the fitted expansion coefficients upwards.
Since we evolve under $H- E_0^\mathrm{est}$, with $E_0^\mathrm{est}$ the measured ground state energy, both signals oscillate at the excitation energies.
All excitation energies of interest therefore lie far inside the Nyquist band $\pi/\delta t = 15.0$\,eV, with the largest excitation energy amounting to $12.91\,$eV at 8 qubits.
Time evolution is implemented using a first-order Suzuki-Trotter decomposition,
\[
    \mathrm{e}^{-\imag H t} \approx \lp \prod_l \mathrm{e}^{-\imag H_l \tau}\rp^k,
\]
with $k=\lceil t/\tau_\mathrm{max}\rceil$ steps of length $\tau = t/k \leq \tau_\mathrm{max} = 0.2\,\mathrm{Ha}^{-1}$.
The longest evolution, at $t=T=22.79$\,Ha$^{-1}$, thus requires $k=114$ Trotter steps.
Each signal is modeled as a single tone, as described in \autoref{subsec:amplitude_and_frequency_fit}, initialized using the trial state's classical energy $\bra{\Tilde{E}_m} H \ket{\Tilde{E}_m}$.

\subsection{Trial states and ground state}
The trial states are constructed from \ac{SCI} states, see Appendix~\ref{app:sci}, from which all Slater determinants with coefficients below a threshold $\varepsilon$ are removed.
We then project that state onto the singlet $S^2 = 0$ sector, considering both the surviving determinants and those that can be reached by applying the $S^2$ operator once.
We use a threshold of $\varepsilon=0.01$ for the systems with 16 and 20 qubits.
For 8 or 12 qubits, this threshold would make the test trivial.
At 8 qubits the trial states achieve fidelities $F_m = |\bra{E_m}\Tilde{E}_m\rangle|^2\geq 0.9999$, and at 12 qubits the trial states already satisfy the desired accuracy requirements.
We therefore truncate more aggressively by setting $\varepsilon = 0.07$ for these smaller systems.

\begin{table*}[ht!]
\centering
\caption{\label{tab:state_prep}\textbf{Trial states and ground state per system size.} Sector dimension: number of determinants with the right electron numbers. $F_m = |\langle E_m|\tilde E_m\rangle|^2$. $w_\mathrm{near}$: largest weight a trial state puts on other eigenstates within $\pi/T$ of its target. $\delta E_0$: measured minus exact ground-state energy, with its shot noise.}
\begin{tabular*}{\linewidth}{@{\extracolsep{\fill}}rccccccccc@{}}
\toprule
Qubits & $(n_e, n_o)$ & Sector dim. & $\varepsilon$ & Determinants / trial state & $\min_m F_m$ & $w_\mathrm{near}$ & $T_\mathrm{ASP}$ & $F_\mathrm{ASP}$ & $\delta E_0$ (meV) \\
\midrule
8 & (4,4) & 36 & 0.07 & 6 - 17 & 0.975 & $1.3\times 10^{-2}$ & 10 & 0.9924 & $-2 \pm 9$ \\
12 & (6,6) & 400 & 0.07 & 11 - 29 & 0.914 & $8.4\times 10^{-3}$ & 13 & 0.9912 & $-3 \pm 5$ \\
16 & (8,8) & 4{,}900 & 0.01 & 354 - 606 & 0.978 & $4.7\times 10^{-4}$ & 28 & 0.9904 & $+11 \pm 3$ \\
20 & (10,10) & 63{,}504 & 0.01 & 708 - 1266 & 0.909 & $3.6\times 10^{-3}$ & 35 & 0.9900 & $+21\pm 2$ \\
\bottomrule
\end{tabular*}
\end{table*}
The states the protocol uses are listed in \autoref{tab:state_prep}.
Using the selected thresholds yields sparse trial states with between 6 and 1266 determinants in a Hilbert space dimension of up to 63,504.
These states overlap with their target eigenstates with fidelities between 0.909 and 0.999.
However, this fidelity metric is not what determines whether excitation energies and oscillator strengths are estimated correctly by \ac{ATHENA}.
Instead, the crucial factor is how the remaining weight distributes across eigenstates.
As explained in \autoref{subsec:amplitude_and_frequency_fit}, weights of nearby states within $\pi/T$, denoted $w_\mathrm{near}$, are absorbed into the fitted tone itself.
Spectral components from states lying beyond $\pi/T$ from the target still bias the single-tone fit, but their effect decreases beyond $\pi/T$ and is not proportional to their distance from the target.
This near weight $w_\mathrm{near}$ never exceeds $1.3\times 10^{-2}$ for any trial state.
The error budget in \autoref{tab:error_budget} confirms that it is mainly $w_\mathrm{near}$, not the fidelity, that governs errors arising from trial-state leakage.
At 16 qubits, where $w_\mathrm{near} = 4.7\times 10^{-4}$ is smallest, state leakage affects excitation energies by no more than 2\,meV.
Further, while a 20-qubit trial state has the lowest fidelity $F_m \approx 0.909$, it does not have the largest leakage error.
That indeed occurs at 8 qubits, where $w_\mathrm{near}$ is largest.

The ground state is prepared via \ac{ASP} using first-order Trotterization.
For this, the qubit Hamiltonian is partitioned into $H_0$, containing only weight-1 Pauli-$Z$ terms, and $H_1$, containing all remaining interaction terms.
Starting from the analytically known ground state of $H_0$, we perform a linear interpolation sweep towards the full Hamiltonian $H = H_0 + H_1$.
The duration of this adiabatic evolution is selected to ensure that the resulting state $\ket{E_0^\mathrm{ASP}}$ satisfies $|\bra{E_0^\mathrm{ASP}}E_0\rangle|^2\geq 0.99$.

A single-tone fit, similar to the one used for estimating excited state energies, is used to read out the estimated ground state energy $E_0^\mathrm{est}$ from the autocorrelation function of the adiabatically prepared state.
Contrary to the time evolution applied to the trial states, this read-out can of course not use the $E_0$-shifted frame.
We therefore evolve under $H - c_I$, where $c_I$ is the qubit Hamiltonian's identity component.
To exclude aliasing, the read-out sampling rate needs to satisfy $1/\delta t \geq \|H - c_I\|_1/\pi$, a constraint that becomes more stringent as system size increases.
The necessary time steps in this case are $\delta t=1,\ 1/3,\ 1/7$ and $1/13$\,Ha$^{-1}$ for 8, 12, 16 and 20 qubits respectively, all sampling the window $[\delta t, 20]\,\mathrm{Ha^{-1}}$.
The achieved fidelities of the ASP ground states are 0.9924, 0.9912, 0.9904 and 0.9900 for 8, 12, 16 and 20 qubits.
As the active space grows, the required adiabatic sweep time increases from 10 to 35\,Ha$^{-1}$, while the energy gap between the ground and the first excited state is lowered from 4.16 to 2.03\,eV.
At 16 and 20 qubits, the read-out ground-state energy deviates from the exact one by several standard deviations ($\delta E_0 = +11\pm 3$ and $+21\pm 2$\,meV, \autoref{tab:state_prep}), i.e., the deviation is systematic rather than stemming from shot noise.
Since $E_0^\mathrm{est}$ sets the reference frame for both measured signals, all excitation energies within a given system size are shifted by the same amount.
As discussed in the error analysis, most of this shift is compensated by the Trotter errors in the excited-state energies.

\subsection{Absorption spectra}
\begin{figure*}[ht!]
    \centering
    \includegraphics[width=\linewidth]{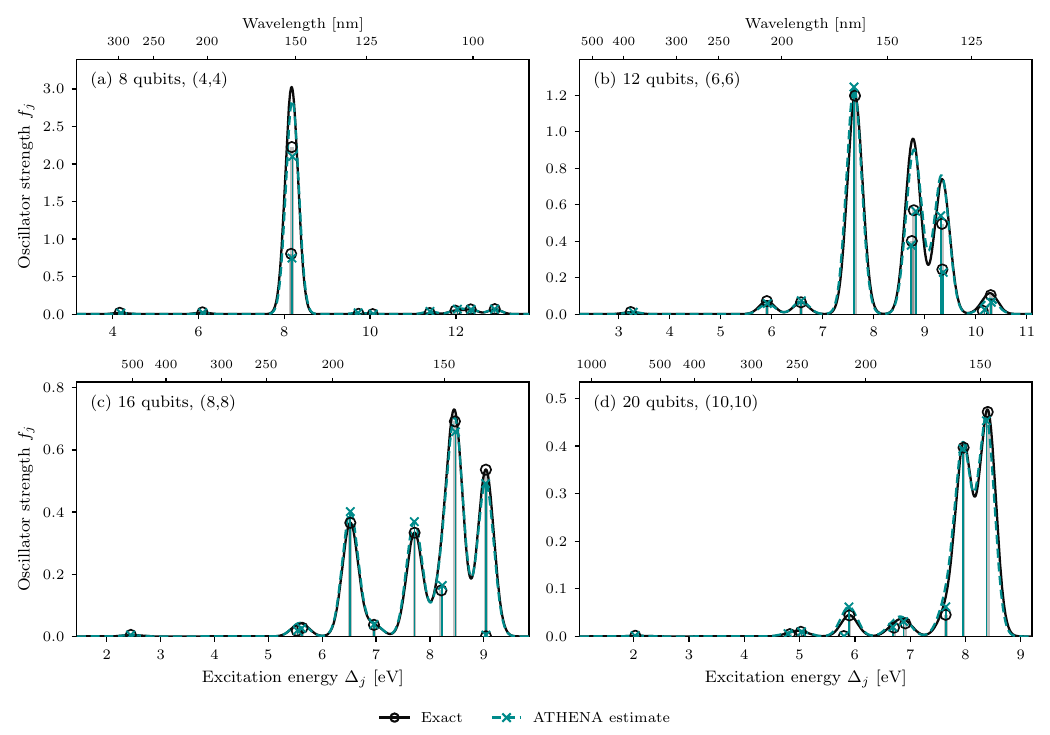}
    \caption{\label{fig:spectra}\textbf{Absorption spectra of azulene for active spaces of increasing size.}
    The black line corresponds to values obtained from exact diagonalization, the teal line are \ac{ATHENA} estimates of the vertical excitation energies $\Delta_j$ and oscillator strengths $f_j$.
    The sticks mark the individual transitions, and the curves are sums of Gaussians with a FWHM of $0.35\,\mathrm{eV}$, one per transition, centered at $\Delta_j$ and scaled to peak at $f_j$.
    The settings of \autoref{tab:hyperparameters} are the same in all panels.}
\end{figure*}
As shown in \autoref{fig:spectra}, \ac{ATHENA} reconstructs spectra that closely match the exact spectra across all system sizes.
Each bright transition is located at the correct energy and with the expected intensity, within the desired accuracy.
The spectra exhibit an energy shift toward lower values as the active space grows: the weak lowest-energy transition moves from 4.16\,eV at 8 qubits to 2.03\,eV at 20 qubits.
This behavior stems from the fact that the restricted Hartree-Fock orbitals are optimized for the ground state, and as a consequence, small active spaces capture the ground state well but miss the necessary configurations for accurately describing excited states.
Enlarging the active space thus energetically lowers the excited states more than the ground state.
Specifically, from 8 to 20 qubits, the ground state energy decreases by 4.3\,eV while the first excited state energy is lowered by 6.4\,eV.
At the same time, the bright band spreads out.
At 8 qubits, two transitions at 8.16 and 8.17\,eV account for 93\,\% of the total oscillator strength distributed among the ten transitions, while at 12 and 16 qubits the combined intensity of the two strongest transitions has fallen to only 56 and 57\,\%, and at 16 qubits the strong absorption extends from roughly 6.5 to 9.0 eV.
The $(4,4)$ active space contains only 20 singlet states and concentrates the intensity in a few transitions; with more active orbitals, further configurations of similar energy enter the window and share the oscillator strength.
Since we target the ten lowest transitions at every size, the energy range covered shrinks as the active space grows, and at 20 qubits it ends at 8.40\,eV, below the strongest transition of that active space.
As a result, the summed oscillator strength for these ten transitions decreases from 3.26 at 8 qubits to 1.02 at 20 qubits.

The spectra also demonstrate the benefit of preparing individual trial states for each transition.
At 8 qubits, the two strongest transitions $j=3$ and $j=4$ are separated by just 14.4\,meV, well below the Fourier resolution limit $\pi/T\approx 3.75\,$eV.
Similarly, transitions 7 and 8 at 12 qubits differ only by 7.8\,meV.
Despite this closeness, both pairs remain resolved as distinct tones rather than merging into a single frequency.
This separation occurs because each trial state overlaps with only one corresponding eigenstate, due to orthogonal polarization axes.
The two states in each pair belong to different molecular symmetry species, with their transition dipole moments aligned along the two perpendicular in-plane directions. One trial state then has negligible overlap (below $10^{-14}$) with the other.
It is therefore the preparation of distinct trial states, not necessarily the evolution time, that enables separation of closely spaced transitions.
The closest pair appears at 16 qubits, where a bright transition ($j=9$, $f=0.54$) and a dark transition ($j=10$, $f<10^{-3}$) are merely 1.8\,meV apart, and both are successfully recovered within the targeted spectrum.
Dark transitions are also captured, since the autocorrelation signal does not depend on the transition dipole moment.
At 8 qubits, for example, the weak transition $j = 6$ has $f \approx 10^{-5}$, and its excitation energy is still estimated to within 14\,meV.

\subsection{Accuracy of excitation energies and oscillator strengths}
\begin{figure*}[ht!]
    \centering
    \includegraphics[width=\linewidth]{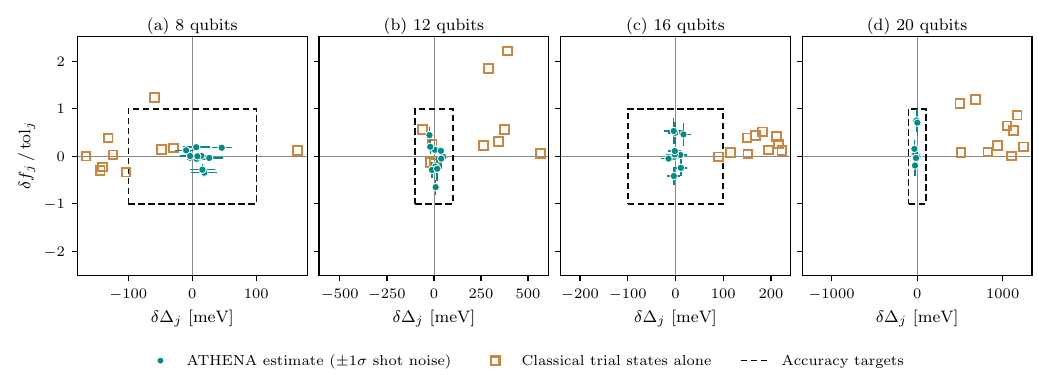}
    \caption{\label{fig:error_box}\textbf{Deviation of every transition from the exact result.}
    Horizontal axes show errors of the excitation energy, vertical axes the error of the oscillator strength in units of its tolerance $\mathrm{tol}_j = \max(0.2 f_j,\, 0.05 f_\mathrm{max})$.
    The tolerance tol$_j$ is the largest deviation the target allows, so the dashed box marks the accuracy targets for every transition ($|\delta\Delta_j| \leq 0.1\,\mathrm{eV}$ and $|\delta f_j| \leq \mathrm{tol}_j$).
    Teal data points show \ac{ATHENA} estimates with their $1\sigma$ shot noise. Orange data points show the values the trial states give classically, with the \ac{SCI} ground state truncated at the same threshold as the trial states.}
\end{figure*}

We require each estimated excitation energy to lie within $0.1\,$eV of the exact one, and each oscillator strength within $\mathrm{tol}_j = \max(0.2f_j,\, 0.05 f_\mathrm{max})$ of the exact one, where $f_\mathrm{max}$ is the largest exact oscillator strength among the $M$ transitions.
The tolerance allows either up to 20\,\% relative error or an absolute error of 5\,\% of the strongest transition.
For the excitation energies, 0.1\,eV corresponds to the lower end of the typical errors of established methods for organic molecules, like CC2, TD-DFT, CASPT2 or ADC(2)~\cite{loos2020quest}.
It is also the required error below which a method can serve as a reference for benchmarking TD-DFT~\cite{liang2022revisiting}.
For oscillator strengths, no comparable accuracy standard exists.
Compared to reference values of near full configuration interaction quality for small molecules, the mean relative errors of established methods are below 25\,\%~\cite{sarkar2021benchmarking}, while two experimental values for the same transition of N$_2$ differ by 25\,\%~\cite{chrayteh2021mountaineering}.
A relative error of 20\,\% is therefore in line with both.
However, for weak transitions a relative error can blow up, which is why benchmark studies excluded transitions with $f < 0.01$ from relative error statistics~\cite{sarkar2021benchmarking} or measure intensity errors relative to the most intense transition~\cite{simons2021transition}.
The latter approach makes the tolerance independent of the overall intensity scale, which we follow by setting the absolute error tolerance to 5\,\% of the largest oscillator strength.

The results in \autoref{fig:error_box} quantify how well classical versus quantum estimates agree with the exact solution.
While classical estimates only achieve the desired accuracy targets 7 out of 40 times, \ac{ATHENA} estimates reach them 40 out of 40 times.
This is because the classical data used as input for \ac{ATHENA} is not precise enough to meet the spectral accuracy requirements.
By combining \ac{ASP}, time evolution, and quantum measurements, the dual-measurement scheme can extract those same quantities with much greater precision.
The largest deviations of the \ac{ATHENA} estimates are 46, 50, 17 and 33\,meV for excitation energies, and 0.35, 0.65, 0.53 and 0.75 in units of the tolerance in the oscillator strengths, for 8, 12, 16 and 20 qubits respectively.

The classical estimates fail mainly in the excitation energies, with errors of up to 166, 565, 223 and 1242\,meV, and their oscillator strengths miss the target for five transitions.
The classical reference energy is a difference of energy expectation values of trial states, $\bra{\tilde E_m}H\ket{\tilde E_m} - \bra{\tilde E_0}H\ket{\tilde E_0}$, affected by the total trial state leakage, in proportion to its distance from the target.
The frequency fitted to the autocorrelation signal, in contrast, is shifted in this way only by the weight within $\pi/T$ of the target, while the weight on distant eigenstates still biases the single-frequency fit, but not in proportion to its distance.
The same trial state thus yields a much more accurate energy once it is time-evolved on a quantum computer.

\subsection{Error budget}
The errors in \autoref{fig:error_box} extend beyond what can be attributed to shot noise.
To identify the other contributing sources of noise, we repeat the simulation without shot noise and switch on the error sources, one after another.
We start from exact time evolution and the exact ground state, which leaves only the trial state leakage.
Subsequently, the Trotter error and finally the ASP ground state together with its $E_0$ estimation are added to the protocol.
\begin{table*}[ht!]
\centering
\caption{\label{tab:error_budget}\textbf{Error budget.} The largest deviation over the $N$ transitions that each source causes, for the excitation energies $\Delta$ [meV] and the oscillator strengths $f$ (in units of their tolerance $\max(0.2 f_j, 0.05 f_\mathrm{max})$).
The first two rows come from noiseless simulations.
The first contains only the trial-state leakage, with exact time evolution and the exact ground state.
The second adds the Trotter error and the \ac{ASP} ground state with its $E_0$ read-out, and lists the change this causes.
The shot-noise row is the 1$\sigma$ shot noise of the run (half of the 16\,-\,84\,\% range of its Monte-Carlo draws), and the last row is the deviation of the run from the exact result.
}
\begin{tabular*}{\linewidth}{@{\extracolsep{\fill}}lrrrrrrrr@{}}
\toprule
 & \multicolumn{2}{c}{8 qubits} & \multicolumn{2}{c}{12 qubits} & \multicolumn{2}{c}{16 qubits} & \multicolumn{2}{c}{20 qubits} \\
Source & $|\delta\Delta|$ & $|\delta f|/\mathrm{tol}$ & $|\delta\Delta|$ & $|\delta f|/\mathrm{tol}$ & $|\delta\Delta|$ & $|\delta f|/\mathrm{tol}$ & $|\delta\Delta|$ & $|\delta f|/\mathrm{tol}$ \\
\midrule
Trial-state leakage (exact evolution, exact ground state) & 27 & 0.08 & 24 & 0.68 & 2 & 0.10 & 21 & 0.38 \\
+ Trotter error, ASP ground state and $E_0$ read-out & 1 & 0.24 & 2 & 0.31 & 2 & 0.37 & 5 & 0.29 \\
Shot noise ($1\sigma$) & 22 & 0.12 & 25 & 0.26 & 21 & 0.27 & 22 & 0.29 \\
Total deviation of the run & 46 & 0.35 & 50 & 0.65 & 17 & 0.53 & 33 & 0.75 \\
\bottomrule
\end{tabular*}
\end{table*}

\autoref{tab:error_budget} groups these last two steps into a single entry because their impacts on the excitation energies nearly cancel: the $E_0$ read-out inherits the same Trotter discretization error as the excited-state energies.
Since these diagnostic runs are purely for analysis purposes and not part of the actual simulation protocol, and because shot noise is disabled during these runs, removing the need for statistical weighting, the noiseless runs fit all signals without weights.

Regarding excitation energy estimates, trial-state leakage and shot noise contribute at comparable magnitudes across system sizes of 8, 12 and 20 qubits, each ranging between 21 to 27\,meV and 22 to 25\,meV, respectively.
At 16 qubits, the leakage error drops to 2\,meV, in line with the choice of a smaller SCI state truncation threshold $\varepsilon = 0.01$ and the minimal near weight in \autoref{tab:state_prep}.
Changes from Trotter errors combined with the \ac{ASP} ground state are limited to no more than 5\,meV for the excitation energies.
For the oscillator strengths, in contrast, no single error source dominates.
In the excitation energies, shot noise remains nearly constant as system size increases, because both the number of measurement shots and evolution time stay fixed.
The values reported in \autoref{tab:error_budget} represent maximum contributions across transitions, and since different sources can carry opposite signs, the individual terms do not sum to a total.
To decrease the total deviation, each error source can be reduced independently; leakage through improved trial states or extended time windows, Trotter error via reduced step sizes or higher-order product formulas, and shot noise by increasing the number of shots.

\subsection{Cost of the runs}
\autoref{tab:hyperparameters} shows the total number of shots per system size.
The autocorrelation signals consume $10\times 4\times 5{,}000 = 2\times 10^5$ shots and the dipole signals $10\times 2\times 5\times 5{,}000 = 5\times 10^5$, at every system size.
Due to a shifting reference frame $H - c_I$, the $E_0$ read-out does grow with system size.
It increases from $1\times 10^5$ shots at 8 qubits (20 time points) to $1.3\times 10^6$ at 20 qubits (260 time points), where it accounts for 65\,\% of all shots.
The deepest circuits contain at most 114 Trotter steps of time evolution and, in the dipole signal and the $E_0$ read-out, an \ac{ASP} sweep of 50 to 175 steps.

Note that the circuits for \ac{ATHENA} require $10^5$ to $10^6$ CNOT gates for $8$ and $12$ qubits, respectively, which is beyond the reach of \ac{NISQ} devices. Thus, the algorithm is rather suited for early fault-tolerance.
To put these costs into perspective and evaluate whether \ac{ATHENA} offers advantage on early fault-tolerant hardware, we compare them with those of a competing method, \ac{iQPE}, in the next section.

\subsection{Comparison with iterative Quantum Phase Estimation}\label{subsec:resources}

\begin{figure}[t]
    \centering
    \includegraphics[width=\linewidth]{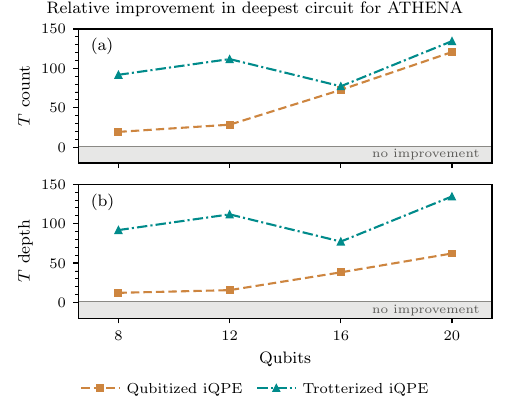}
    \caption{\label{fig:resource_ratio}\textbf{Deepest circuit of \ac{iQPE} relative to \ac{ATHENA} for azulene.}
    Ratio of $T$-count (a) and $T$-depth (b) of the deepest \ac{iQPE} circuits to those of \ac{ATHENA}. Here, the deepest circuit is the one with the highest number of $T$-gates that are executed within one shot. The gray area indicates the range where ratios are $\leq 1$, i.e. where \ac{ATHENA} offers no improvement over \ac{iQPE}.
    All methods obtain the $M=10$ lowest excitation energies within an error of $0.1\,$eV and their oscillator strengths fulfill the mixed criterion $\max(0.2f_j, 0.05 f_\mathrm{max})$.}
\end{figure}

\ac{iQPE} is considered among the most efficient algorithms for computing eigenvalues on fault-tolerant quantum computers~\cite{dobsicek2007arbitrary,stockinger2026sample}, and it can also be used to compute spectra as follows.
First, the dipole state $r_p\ket{E_0}$ is prepared via block encoding of the dipole operator $r_p$, which is applied to an approximate ground state. Thereafter, phase estimation on this superposition state yields the eigenvalue $E_j$ with a probability $P_p(j) \propto |\bra{E_j}r_p\ket{E_0}|^2/\braket{r_p^2}_0$~\cite{roggero2019dynamic}.
The histogram of multiple runs yields approximate excitation energies and oscillator strengths.
We use semi-classical \ac{iQPE}, which replaces the inverse quantum Fourier transform by measurements of a single ancilla qubit and classically controlled rotations~\cite{griffiths1996semiclassical,dobsicek2007arbitrary}.
Note that this version yields the same histogram as textbook QPE and that the results for textbook QPE would be similar, as the resources for the inverse quantum Fourier transform are negligible compared to the rest of the circuit.
To estimate the energies of a Hamiltonian with \ac{iQPE}, it must be implemented via unitary operations. For this, we consider two variants. That is, Trotterization, which uses the same product formula as \ac{ATHENA}~\cite{lloyd1996universal}, and qubitization, which implements a quantum walk from a block encoding of $H$ and can produce lower resources at the cost of more ancilla qubits~\cite{low2019hamiltonian,babbush2018encoding}.

We choose the number of $T$-gates as a proxy for the runtime, as they dominate the cost on fault-tolerant hardware due to costly magic state distillation~\cite{kivlichan2020improved,babbush2018encoding}.
Moreover, to enable a fair comparison, we use the same target errors and the same adiabatically prepared ground state for all methods.
For the \ac{ATHENA} algorithm, the settings are written in \autoref{tab:hyperparameters}, while for \ac{iQPE}, $E_0$ and every $E_j$ are estimated to an error of $0.05\,$eV, and the number of shots is set such that all oscillator strengths meet their tolerance with a confidence of $0.9$.
For details on the resource estimation, we refer to Appendix~\ref{app:resource_estimation}.

The main results of the resource estimation are shown in \autoref{fig:resource_ratio}. Here, we plot ratios of (a) the $T$-count and (b) of the $T$-depth (i.e. the number of sequential layers of $T$-gates when $T$-gates acting on different qubits are executed in parallel) of the deepest \ac{iQPE} circuits to those of \ac{ATHENA}. Here, the deepest circuit is the one that executes the highest number of $T$-gates in one coherent circuit. For \ac{ATHENA}, this is a dipole-signal circuit at final time $T$, while for \ac{iQPE}, the deepest circuit is the final run after all $m$ iterations together with one dipole state preparation.

For all system sizes, we obtain relative improvements in the $T$-count of the deepest circuit of $1$ - $2$ orders of magnitude for \ac{ATHENA}.
The ratio between the number of $T$ gates required for qubitized \ac{iQPE} versus \ac{ATHENA} increases with system size, from $19$ at 8 qubits to $121$ at 20 qubits.
For Trotterized \ac{iQPE}, this ratio lies between $77$ and $112$ up to 16 qubits and reaches $134$ at 20 qubits.
At 16 qubits, the ratio is slightly reduced which can be explained as follows.
For this system size, smaller times are required to ensure that all phases are within one period, as the 1-norm $\lambda$ increases. Thus, one Trotter step is sufficient, however, at the cost of one more \ac{iQPE} iteration. This yields exactly the same total number of Trotter steps, which is the reason why the absolute circuit depth only grows less than for \ac{ATHENA}, lowering the ratio.
In contrast, the circuit depth for \ac{ATHENA} is increased due to larger adiabatic evolution times (see \autoref{tab:hyperparameters}).
In $T$-depth, the ratios of Trotterized \ac{iQPE} and \ac{ATHENA} are the same, while those of qubitized \ac{iQPE} are about half as large, as its $T$-gates parallelize better. Here, we obtain relative improvements for \ac{ATHENA} up to a factor of $62$.
The reason for the improvement is that the evolution time of \ac{iQPE} is set by the target precision, $T_{\max}\gtrsim\pi/\Delta E$, while that of \ac{ATHENA} is set by the trial states and constant for the considered systems.

In Appendix~\ref{app:resource_results}, \autoref{fig:resources}, we also show total $T$-counts (i.e., the number of $T$-gates summed over all circuits and shots) for the different algorithms. Here, the $T$-counts for \ac{ATHENA} and both \ac{iQPE} methods are in the same order of magnitude.
Therefore, when only a limited number of logical $T$-gates can be executed per circuit at sufficiently low logical error rates, as expected for early fault-tolerant devices, the depth of a single circuit is decisive.
Since the deepest circuit of \ac{ATHENA} requires up to 2 orders of magnitude fewer $T$-gates than that of \ac{iQPE}, with an advantage that increases with system size, we expect a regime in which \ac{ATHENA} can be executed while \ac{iQPE} cannot.
Thus, \ac{ATHENA} can be executed with up to 2 orders of magnitude shallower circuits than those of \ac{iQPE}, at a comparable total runtime.

Note that our estimates are also in favor of \ac{iQPE}.
That is, phase estimation has two limitations that we do not account for.
First, \ac{iQPE} resolves energies only up to its bin width of at most $0.1\,$eV, so that lines that are closer than that yield only their combined weight and a single energy.
Second, for phases that are not exact binary fractions, the Fej\'er kernel of finite-bit phase estimation spreads the weight of each line over neighboring bins, which biases the oscillator strengths even for infinitely many shots, whereas we assume exact binary phases.
Both limitations and further assumptions in favor of \ac{iQPE} are discussed in Appendix~\ref{app:resource_estimation}.
A practical implementation of \ac{iQPE} would therefore likely require more resources than estimated here, or adapted protocols, such as entanglement-assisted phase estimation \cite{sakuma2024entanglement}, that address these limitations.
\ac{ATHENA}, in contrast, reports lines of close pairs within the targets, as they are separated by the trial states rather than by the evolution time.

\section{Conclusion\label{sec:conclusion}}
We have introduced \ac{ATHENA}, a dual-measurement scheme that obtains UV/Vis absorption spectra from circuits up to two orders of magnitude shallower than those of phase estimation.
Compared to \ac{iQPE} with the same accuracy targets and the same ground-state preparation, the deepest circuit of \ac{ATHENA} for azulene requires one to two orders of magnitude fewer $T$-gates, with the largest advantage at 20 qubits, while the total $T$-counts of both approaches are of the same order of magnitude.
These estimates even favor \ac{iQPE}, as they ignore, for instance, that it cannot separate transitions that lie closer together than its bin width.
The advantage arises because the evolution time of \ac{ATHENA} is set by the trial states rather than by the target precision, so that one deep coherent evolution is replaced by many short and independent circuits.
\ac{ATHENA} is therefore suitable for early fault-tolerant quantum computers, in which the number of logical gates per circuit is expected to be limited.

For each target transition, a classically computed trial state enters two Hadamard tests.
An autocorrelation signal yields the energy of the target eigenstate and the trial state's overlap with it.
A dipole signal oscillates at the same frequency with an amplitude given by this overlap times the transition dipole moment, and the ratio of both amplitudes cancels the overlap.
The dipole operator is measured in its eigenbasis on the system register of the Hadamard test, so that neither a block encoding nor post-selection is needed.
Both signals are analyzed with single-tone fits, whose precision improves with more shots rather than longer evolution times.

In simulations of azulene in active spaces of 8 to 20 qubits, which include shot noise, the Trotter error and an adiabatically prepared ground state, \ac{ATHENA} met the accuracy targets for all 40 transitions, with excitation energies within 0.1\,eV and oscillator strengths within $\max(0.2 f_j,\, 0.05 f_\mathrm{max})$ of the exact values.
This required signals up to $T = 22.79\,\mathrm{Ha}^{-1}$ with 5,000 shots per circuit, and the trial states by themselves met the targets for only 7 of the 40 transitions.
Because every transition has its own trial state, \ac{ATHENA} also recovered pairs of transitions only 1.8 to 14.4\,meV apart, far below the resolution limit $\pi/T \approx 3.75\,$eV of the signals, as well as dark transitions.
The accuracy is not limited by the fidelity of the trial states but mainly by the weight they place on eigenstates within the resolution limit of their target.

Several questions remain open on the way to molecules beyond the reach of classical methods.
First, as the active space grows, more eigenstates fall within the resolution limit of each target, so the trial states have to become more accurate, or the signals need to be evolved longer.
The length in time for the signals, as then required for \ac{ATHENA}, can be compared with the required length for \ac{iQPE}.
For a precision $\epsilon$, iQPE needs evolution times of at least $T\gtrsim \pi/\epsilon$~\cite{ding2023even}, and longer ones once two transitions lie closer together than its bin width.
For \ac{ATHENA}, the weight $w$ that a trial state places on other eigenstates shifts the fitted energy by at most $w\pi/T$, see \autoref{subsec:amplitude_and_frequency_fit}.
This bias therefore stays below $\epsilon$ once $T\gtrsim w\pi/\epsilon$, which is only a fraction $w$ of the evolution time needed for iQPE.
Also in the dipole signal, an unresolved eigenstate enters only with the amplitude that the trial state places on it, whereas in iQPE every eigenstate within a bin contributes its full intensity.
The ratio of the evolution times between \ac{ATHENA} and \ac{iQPE} is thus bounded by the weight that the trial states place on other eigenstates, and how this weight develops in larger active spaces or with different state preparation techniques is the central question.
Second, at 20 qubits the $E_0$ read-out already accounts for 65\,\% of all shots, since its sampling interval shrinks with the 1-norm of the Hamiltonian.
Ways of improving this could greatly reduce the overall algorithm cost.
Finally, further optimizations and methods of implementation could significantly reduce circuit depths.
It is therefore an interesting question how shallow the required circuit depths can become.

\section*{Acknowledgements}
This work is part of the Munich Quantum Valley, which is supported by the Bavarian state government with funds from the Hightech Agenda Bayern Plus.

\section*{Author Contributions}
L.N.: Conceptualization, Data curation, Formal analysis, Investigation, Methodology, Software, Validation, Visualization, Writing - original draft, Writing - review and editing.
N.S.: Conceptualization, Data curation, Formal analysis, Investigation, Methodology, Software, Validation, Visualization, Writing - original draft, Writing - review and editing.
M.K.: Conceptualization, Writing - original draft, Writing - review and editing. 
M.J.H.: Conceptualization, Funding acquisition, Project administration, Supervision, Writing - original draft, Writing - review and editing.

\section*{Data Availability Statement}
The data that support the findings of this article are available upon request.

\section*{Conflicts of Interest}
M.J.H. is a shareholder of Quint Computing GmbH.

\section*{AI Use Disclosure}
Claude Opus 5.5 (Anthropic) was used to suggest wording for some sentences, check the consistency of numerical estimates, edit the language of the revised text and cover letter, and improve the code used to generate data and figures. No data, figures, or results were generated by the AI. The authors directed its use, reviewed and independently verified all suggestions and numerical values, and take full responsibility for the manuscript.

\bibliography{literature}

\appendix
\makeatletter
\renewcommand{\thesubsection}{\thesection\arabic{subsection}}
\renewcommand{\p@subsection}{}
\renewcommand{\p@paragraph}{\thesubsection\,}
\let\revtex@paragraph\paragraph
\renewcommand{\paragraph}[1]{\revtex@paragraph{#1}\Hy@MakeCurrentHrefAuto{paragraph}\Hy@raisedlink{\hyper@anchorstart{\@currentHref}\hyper@anchorend}}
\makeatother

\section{Determining Trial States\label{app:sci}}
The trial states are computed classically with the selected configuration interaction solver of PySCF~\cite{sun2018pyscf}, in the same active space and with the same restricted Hartree-Fock orbitals as the Hamiltonian.
Even though this is an inefficient implementation for large active spaces, for small active spaces as the ones in this work, the selected space reaches the full \ac{CI} space. That is, a more efficient solver would yield the same states, which is why we do not investigate more precise classical solvers.
Rather, because we do not want to assume access to nearly exact eigenstates, we truncate the trial states below a certain threshold, which we describe below.
The solver is run for $M+20 = 30$ roots with the settings $\texttt{select\_cutoff} = 10^{-5}$, $\texttt{ci\_coeff\_cutoff} = 5\times 10^{-4}$ (the default in PySCF), and $\texttt{max\_cycle} = 30$.
More roots than trial states are necessary because some of them are not singlet states.
Of the roots with $\langle S^2\rangle = 0$, sorted by energy, the lowest is the SCI ground state $\ket{\Tilde{E}_0^\mathrm{SCI}}$, and the next $M$ are the trial states $\ket{\Tilde{E}_m^\mathrm{SCI}}$.
The SCI ground state enters only the classical baseline of \autoref{fig:error_box}, which takes the excitation energy $\bra{\Tilde{E}_m} H \ket{\Tilde{E}_m} - \bra{\Tilde{E}_0} H \ket{\Tilde{E}_0}$ and the transition dipole moment between $\ket{\Tilde{E}_0}$ and $\ket{\Tilde{E}_m}$ orthogonalized to it.

The trial states $\ket{\Tilde{E}_j}$ correspond to the SCI states $\ket{\Tilde{E}_j^\mathrm{SCI}}$ where all Slater determinants with coefficients $|c|<\varepsilon$ are removed from each state.
This truncated state is in general no longer an $S^2$ eigenstate.
We therefore collect the remaining determinants together with those that one application of $S^2$ reaches from them, diagonalize $S^2$ in that subspace, and project the truncated state onto the $S^2$ eigenstates with eigenvalue 0.
After normalization, the result is an exact singlet.
It is worth noting that this is not the projection onto the full singlet subspace of the sector, as that can reach further determinants.
For our trial states the two do coincide with fidelities of at least 0.9998. 

\section{Measuring Hermitian Operators in Hadamard Tests\label{app:garbage_state}}
The autocorrelation signal is the real part of an expectation value of the unitary $\mathrm{e}^{\imag Ht}$, which a standard Hadamard test measures.
The dipole signal $s_m^{(p)}(t) = \Re\bra{\tilde E_m}\mathrm{e}^{\imag Ht}\, r_p\ket{E_0}$, in contrast, is a matrix element of the non-unitary operator $r_p$ between two different states.
Faehrmann et al.~\cite{faehrmann2025shadow} showed that the system register at the end of a Hadamard test, the so-called garbage state which is typically discarded, can be measured to gain useful information.
For a Hadamard test with input state $\rho$, a unitary $U$ is applied when the ancilla is in $\ket{1}$ and a second unitary $W$ is applied when it is in $\ket{0}$.
Measuring an observable $O$ on the system register together with the ancilla in the $Z$ basis then yields $\Re\,\tr(W^\dagger O U\rho)$~\cite{faehrmann2025shadow}.
We use this result and build on it to obtain the desired signals.
First, $U$ and $W$ prepare two different states from $\ket{0}^{\otimes n}$, the time-evolved trial state and the \ac{ASP} ground state, which turns the measured quantity into a transition matrix element, the dipole signal.
Second, instead of employing classical shadows, we measure the single observable $r_p$ in its eigenbasis after an orbital rotation, so that one measurement setting per dipole component and time point suffices.
Throughout, $H$ stands for $H - E_0^\mathrm{est}$, the frame in which both signals are evolved.

\begin{figure}[ht!]
    \centering
    \definecolor{hsTeal}{HTML}{008B8B}
    \definecolor{hsPeru}{HTML}{CD853F}
    \newcommand{\prepgate}[1]{\gate[style={fill=hsPeru!15, draw=hsPeru}]{#1}}
    \newcommand{\evogate}[1]{\gate[style={fill=hsTeal!12, draw=hsTeal}]{#1}}
    \textbf{(a)} Autocorrelation signal\\[4pt]
    \begin{quantikz}[row sep={0.85cm,between origins}, column sep=0.28cm]
        \lstick{$\ket{0}$} & \gate{H} & & \ctrl{1} & \gate{H} & \meter{} & \setwiretype{c} \rstick{$a$} \\
        \lstick{$\ket{0}^{\otimes n}$} & \qwbundle{n} & \prepgate{U_m} & \evogate{\mathrm{e}^{-\imag Ht}} & & & \rstick{\footnotesize discarded}
    \end{quantikz}\\[10pt]
    \textbf{(b)} Dipole signal\\[4pt]
    \begin{quantikz}[row sep={0.85cm,between origins}, column sep=0.28cm]
        \lstick{$\ket{0}$} & \gate{H} & \ctrl{1} & \ctrl{1} & \octrl{1} & \gate{H} & \meter{} & \setwiretype{c} \rstick{$a$} \\
        \lstick{$\ket{0}^{\otimes n}$} & \qwbundle{n} & \prepgate{U_m} & \evogate{\mathrm{e}^{-\imag Ht}} & \prepgate{U_\mathrm{ASP}} & \gate{V_p} & \meter{} & \setwiretype{c} \rstick{$z$}
    \end{quantikz}
    \caption{\label{fig:hadamard_shadow}\textbf{Hadamard-test circuits of \ac{ATHENA}.}
    The top wire is the ancilla, the bottom wire the system register of $n$ qubits.
    Orange boxes prepare states, $U_m\ket{0}^{\otimes n} = \ket{\tilde E_m}$ and $U_\mathrm{ASP}\ket{0}^{\otimes n} = \ket{E_0^\mathrm{ASP}}$, and teal boxes evolve under $H - E_0^\mathrm{est}$ for time $t$.
    (a)~The trial state is prepared on the system register, time evolution is applied in controlled fashion, and the system register is discarded.
    The mean of the ancilla outcome $a = \pm 1$ is $\tilde s_m(t)$.
    (b)~The trial state and its time evolution act when the ancilla is in $\ket{1}$ (controlled unitary), the ground-state preparation when it is in $\ket{0}$ (anti-controlled unitary).
    The orbital rotation $V_p$ into the eigenbasis of $r_p$ acts on the system register only, and all qubits are measured.
    The mean of $a\lambda_z$, with $\lambda_z$ the eigenvalue of $r_p$ on the bitstring $z$, is the dipole signal $s_m^{(p)}(t)$.}
\end{figure}
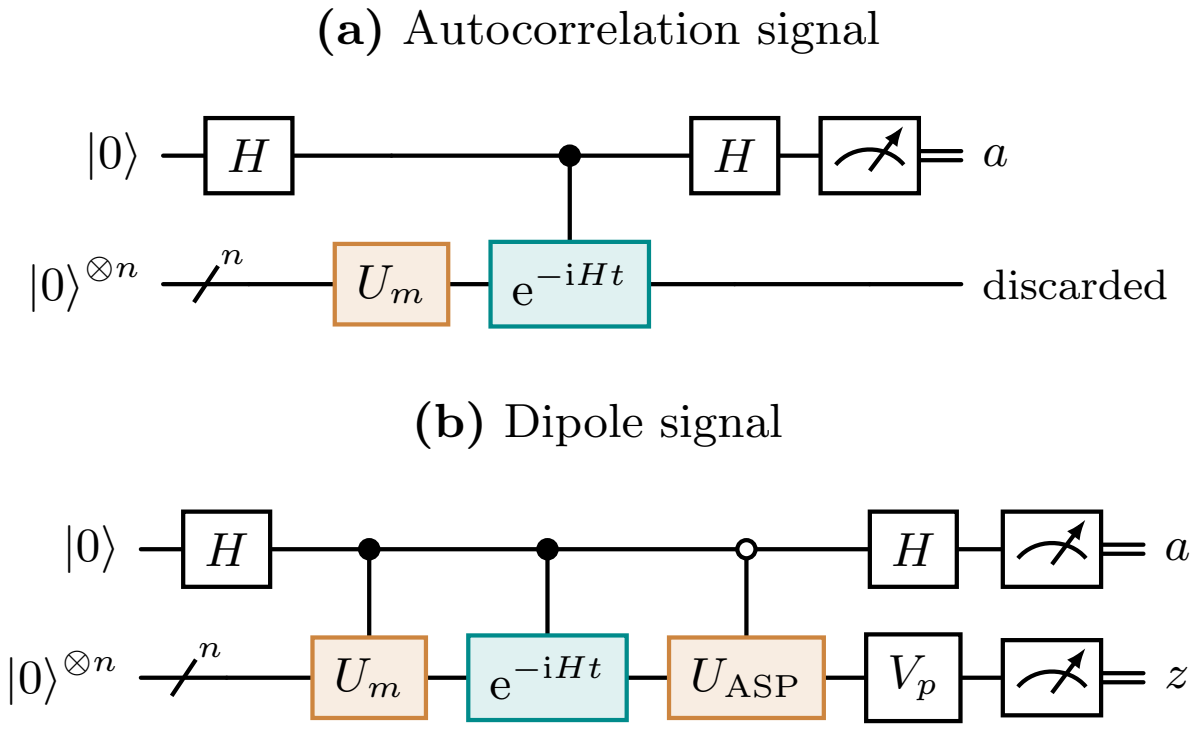

In both circuits, the controlled operations prepare the system state $\ket{\phi_0}$ in the branch where the ancilla is in $\ket{0}$, and $\ket{\phi_1}$ in the $\ket{1}$ branch.
A Hadamard gate on the ancilla then yields
\begin{align}
    \frac{1}{2}\lb \ket{0}\otimes\lp\ket{\phi_0}+\ket{\phi_1}\rp + \ket{1}\otimes\lp\ket{\phi_0}-\ket{\phi_1}\rp\rb.
\end{align}
Let $O$ be a Hermitian observable on the system register and $V$ a unitary that rotates its eigenbasis into the computational basis, $O = V^\dagger \lp\sum_z \lambda_z \ket{z}\bra{z}\rp V$.
Applying $V$ to the system register and measuring all qubits in the $Z$ basis returns the ancilla outcome $a = \pm 1$ together with a bitstring $z$, with probability
\begin{align}
    P(a, z) = \frac{1}{4}\labs\bra{z}V\lp\ket{\phi_0} + a\ket{\phi_1}\rp\rabs^2.
\end{align}
Since $|x + y|^2 - |x - y|^2 = 4\,\Re(x^* y)$, the product $a\lambda_z$ of both outcomes has the expectation value
\begin{align}
    \sum_{a=\pm 1}\sum_z a\,\lambda_z\, P(a,z) = \Re\bra{\phi_0}O\ket{\phi_1} = \Re\bra{\phi_1}O\ket{\phi_0}, \label{eq:garbage_estimator}
\end{align}
where the last step uses that $O$ is Hermitian.
For $O = 1$, the system register does not need to be measured, and \autoref{eq:garbage_estimator} reduces to the standard Hadamard test, $\langle a\rangle = \Re\braket{\phi_1|\phi_0}$.
Since every shot returns a value $|a\lambda_z| \leq \|O\|$, the variance per shot is bounded by $\|O\|^2$.
Both signals are real parts, so no phase gate on the ancilla is needed.

In the autocorrelation circuit, \autoref{fig:hadamard_shadow}(a), the trial state is prepared in both branches and only the time evolution is controlled, so that $\ket{\phi_0} = \ket{\tilde E_m}$ and $\ket{\phi_1} = \mathrm{e}^{-\imag Ht}\ket{\tilde E_m}$.
With $O = 1$, \autoref{eq:garbage_estimator} gives $\langle a\rangle = \Re\bra{\tilde E_m}\mathrm{e}^{\imag Ht}\ket{\tilde E_m} = \tilde s_m(t)$.
In the dipole circuit, \autoref{fig:hadamard_shadow}(b), the trial state and its time evolution act only in the $\ket{1}$ branch and the \ac{ASP} ground state only in the $\ket{0}$ branch, so that $\ket{\phi_1} = \mathrm{e}^{-\imag Ht}\ket{\tilde E_m}$ and $\ket{\phi_0} = \ket{E_0^\mathrm{ASP}}$.
With $O = r_p$, \autoref{eq:garbage_estimator} gives
\begin{align}
    \langle a\lambda_z\rangle = \Re\bra{\tilde E_m}\mathrm{e}^{\imag Ht}\,r_p\ket{E_0^\mathrm{ASP}},
\end{align}
which is the dipole signal of \autoref{eq:signal_B}, with the ground state replaced by its \ac{ASP} approximation.

For a general observable, no single basis diagonalizes $O$.
It is then split into groups of commuting Pauli strings, each measured in its own basis, and the shots are distributed across the groups.
However, since the dipole operator is a quadratic fermionic operator, it can be diagonalized analytically, and the corresponding basis rotation is implemented with $\frac{n}{2}(\frac{n}{2}-1)/2$ Givens rotations per spin species~\cite{kivlichan2018quantum}.
Using the Jordan-Wigner mapping, the resulting operator is diagonal in the computational basis.
All Pauli strings of $r_p$ are thus estimated from the same measurement settings, with one circuit per dipole component and time point.
Since $V_p$ acts after both branches have been prepared, it is not controlled.

\section{Resource Estimation\label{app:resource_estimation}}
In the following, we explain how resources are estimated for the \ac{ATHENA} algorithm and competing phase-estimation-based approaches. We compare the algorithms by their $T$-complexity, since in (early) fault-tolerant quantum computing $T$-gates dominate the runtime~\cite{kivlichan2020improved,babbush2018encoding}. For each method, we report the total $T$-count and the $T$-count of the deepest circuit, as well as the corresponding $T$-depths. The rotation synthesis is identical for all methods, and therefore we describe it first.

To synthesize arbitrary single-qubit $R_Z(\theta)$ rotations, the expected cost for repeat-until-success synthesis is $1.15\log_2(1/\delta)+9.2$ $T$-gates for accuracy $\delta$ \cite{bocharov2015efficient}.
For circuits with multiple rotations, we group them into blocks and assign a total synthesis error of $\epsilon_\mathrm{RS}=10^{-3}$ to each block. Thus, a block of $R$ rotations costs
\begin{align}
    \mathcal{T}_\mathrm{RS}(R) = R\left\lceil 1.15\log_2\frac{R}{\epsilon_\mathrm{RS}} + 9.2\right\rceil \label{eq:rs_cost}
\end{align}
$T$-gates.
Note that we denote $T$-depths by $\mathcal{D}$, with the same labels as the corresponding $T$-counts. If the $R$ rotations of a block are executed in $\ell$ sequential layers, the block has a $T$-depth of $\mathcal{D}_\mathrm{RS}(R,\ell)=\ell\,\mathcal{T}_\mathrm{RS}(R)/R$.
We apply this synthesis strategy for all methods used in this work, i.e. the $T$-complexity follows from the number of rotations and other non-Clifford gates. We will first derive the resources for \ac{ATHENA}, followed by those required for \ac{iQPE}.

\subsection{\ac{ATHENA} algorithm}
The circuits of the \ac{ATHENA} algorithm consist of four building blocks. That is, the trial state preparation (a) and the time evolution (b) for both signals, as well as the ground state preparation (c) and the dipole basis change (d) only for the dipole signal. After explaining these building blocks in the following, we derive the $T$-complexity (e) and explain our error budget (f).

\paragraph{Trial states.}
A trial state $\ket{\tilde E_m}=\sum_{j=1}^{d_m}a_j\ket{x_j}$ is a real $n$-qubit superposition of $d_m$ computational basis states $x_j$. The state can be prepared with the sparse state preparation algorithm described in Ref. \cite{malvetti2021quantum}. Here, pivoting permutations are used to group all non-zero amplitudes onto a smaller subspace, in which dense techniques such as $R_y$ trees are applied. These binary trees consist of $s=\lceil\log_2 d_m\rceil$ levels of $R_y$ rotations, where level $k=0,\dots,s-1$ rotates qubit $k+1$ by one of $2^k$ angles, selected by the state of qubits $1,\dots,k$. This yields a total number of non-Clifford single-qubit rotations of $\sum_{k=0}^{s-1} 2^k = 2^s -1$. Moreover, the permutation consists of at most $d_m$ pivot steps, each made of CNOTs and one multi-qubit C$^s$NOT-gate. Here, the C$^s$NOT gate decomposes into $s-1$ AND gates at 4 $T$-gates each~\cite{gidney2018halving}.

The $2^s-1$ non-Clifford rotations can either be synthesized via \autoref{eq:rs_cost}, or implemented by a \ac{QROM}. When using a \ac{QROM}, the angles of each level are first loaded into a $b$-qubit register. An adder then reads the angle register and performs a rotation to qubit $k+1$.  Finally, the register is reset by applying the \ac{QROM} again and reused for the next level~\cite{low2024trading,gidney2018halving}.
Here, we choose $b=\lceil\log_2(\pi s/\epsilon_\mathrm{RS})\rceil$. The angles are rounded to the nearest of $2^b$ grid points, which are spread evenly over one full period of $R_y(\theta)$, i.e., over $[0,4\pi)$. Thus, each $R_y(\theta)$ is changed by at most $\pi/2^b$ in operator norm and the state after $s$ levels has an error of at most $s\pi/2^b\le\epsilon_\mathrm{RS}$.
Each \ac{QROM} over $2^k$ angles requires $4(2^k-2)$ $T$-gates~\cite{babbush2018encoding}, each addition $4(b-1)$ $T$-gates, and the phase-gradient state (used for the adder) is prepared once per circuit with one $T$-gate and $b-3$ synthesized rotations.
The $T$-count for the state preparation then reads
\begin{align}
    \mathcal{T}_\mathrm{trial}(d_m) &= 4(s-1)\,d_m + \min\lb \mathcal{T}_\mathrm{QROM}(s),\ \mathcal{T}_\mathrm{RS}(2^s-1)\rb, \label{eq:t_gates_trial}\\
    \mathcal{T}_\mathrm{QROM}(s) &= 8(2^s-2s) + 4s(b-1) + 1 + \mathcal{T}_\mathrm{RS}(b-3) \nonumber
\end{align}
where we use the cheaper version of both methods. The $T$-depth $\mathcal{D}_\mathrm{trial}(d_m)$ is half of the $T$-count of permutations, \ac{QROM}s and additions, which consist of AND gates with a $T$-depth of 2~\cite{gidney2018halving}. In addition, the $R_y(\theta)$-tree, whose rotations act in sequence, has a depth of $\mathcal{T}_\mathrm{RS}(2^s-1)$. For the adder, some gates can be parallelized, yielding a depth of $\mathcal{D}_\mathrm{RS}(b-3,1)$.

For the readout of the dipole signal, the trial state has to be controlled on the Hadamard-test ancilla. Here, only the tree needs to be controlled, but not the permutation.
That is, if the ancilla is in $\ket{0}$, the tree is not applied and the permutation acts on $\ket{0^n}$. It leaves the state unchanged, as long as no basis state $\ket{x_j}$ is assigned to index $0$.
To keep index $0$ free, $d_m+1$ indices are required, i.e., $s=\lceil\log_2(d_m+1)\rceil$.
Controlling the $R_y$-tree adds one more control to every tree level, which doubles the synthesized rotations to $2^{s+1}-2$. If rotations are prepared with the \ac{QROM}, one AND gate per \ac{QROM} is added.
Hence, the controlled trial-state $T$-count $\mathcal{T}^\mathrm{c}_\mathrm{trial}(d_m)$ follows from \autoref{eq:t_gates_trial} with $8(2^s-s-1)$ instead of $8(2^s-2s)$ in $\mathcal{T}_\mathrm{QROM}$ and $\mathcal{T}_\mathrm{RS}(2^{s+1}-2)$ instead of $\mathcal{T}_\mathrm{RS}(2^s-1)$. With the same replacements, the $T$-depth $\mathcal{D}^\mathrm{c}_\mathrm{trial}(d_m)$ also follows from that of the uncontrolled preparation.

\paragraph{Time evolution.}
To implement the time evolution $\mathrm{e}^{-\imag (H-E_0)t}$ we use a first-order Trotter formula \cite{trotter1959product,lloyd1996universal} over the $L$ non-identity Pauli strings $P_i$ of $H$. Here, we order the Pauli strings in particle-number-conserving groups. Since the strings in each group commute, we order them such that strings with disjoint support follow each other. With this ordering, their rotations can be executed in parallel, which lowers the $T$-depth without changing the unitary.
A circuit evolving for time $t$ uses $r(t)=\lceil t/\tau_\mathrm{max}\rceil$ Trotter steps with $\tau_\mathrm{max}=0.2$. The Pauli exponentials are implemented with Pauli gadgets \cite{whitfield2011simulation}. In a Hadamard test, the evolution is controlled, and each controlled Pauli exponential requires two $R_z$ rotations \cite{babbush2018encoding}.
Therefore, the number of non-Clifford single-qubit rotations is $R_\mathrm{evo}(t) = 2L\,r(t) + 1$ and they decompose into $\mathcal{T}_\mathrm{evo}(t) = \mathcal{T}_\mathrm{RS}(R_\mathrm{evo}(t))$ $T$-gates. Note that the $+1$-term comes from the identity term in $H-E_0$ which is implemented as a phase gate acting on the ancilla.
This is different for the $E_0$ read-out, which evolves under $H-c_I$, i.e., without the identity term, so that $\mathcal{T}^{(0)}_\mathrm{evo}(t) = \mathcal{T}_\mathrm{RS}(2L\,r(t))$.
For the $T$-depth, we count the layers of parallel Pauli exponentials $N_\mathrm{layer}(t)$ which yields $\mathcal{D}_\mathrm{evo}(t)=\mathcal{D}_\mathrm{RS}(R_\mathrm{evo}(t),2N_\mathrm{layer}(t))$ and $\mathcal{D}^{(0)}_\mathrm{evo}(t)=\mathcal{D}_\mathrm{RS}(2L\,r(t),2N_\mathrm{layer}(t))$.

\paragraph{Ground state preparation.}
The ground state is prepared by \ac{ASP} \cite{nutzel2026ground,aspuru2005simulated}. We split the  Pauli Hamiltonian $H=\sum_{i=1}^{L}c_iP_i$ into $H_0$, which contains the weight-1 Pauli-$Z$ terms, and $H_1 = H - H_0$, which contains the remaining terms. Note that the chosen $H_0$ commutes with $S^2$ and with the particle number. Its ground state in the target sector is a single Slater determinant $\ket{\Phi_0}$, which is classically determined. The initial state $\ket{\Phi_0}$ is then evolved under a linear sweep
\begin{align}
    H(u) = H_0 + u\,H_1 \quad u = t/T_\mathrm{ASP}\in[0,1]
\end{align}
to obtain the approximate ground state of $H(u)$.
To implement the time evolution, the exponential is divided into $K=\lceil T_\mathrm{ASP}/\tau_\mathrm{max}\rceil$ blocks of length $\tau = T_\mathrm{ASP}/K$ where each $H(u)$ is evolved at the block midpoint $u_k = (k-\frac{1}{2})/K$. A block is implemented with a first-order Trotter formula with the same particle-number-conserving ordering as the time evolution,
\begin{align}
    \ket{E_0^\mathrm{ASP}} = \prod_{k=1}^{K}\prod_{i=1}^{L}\mathrm{e}^{-\imag\tau\, s_i(u_k)\, c_i P_i}\ket{\Phi_0}.
\end{align}
Here, $s_i(u)=1$ if $P_i$ belongs to $H_0$ and $s_i(u)=u$ otherwise.
We choose the sweep times $T_\mathrm{ASP}$ (see \autoref{tab:hyperparameters}) such that the fidelity of the \ac{ASP}-state and the exact ground state is $|\braket{E_0^\mathrm{ASP}|E_0}|^2\geq 0.99$.
Every block contains one rotation per Pauli string of $H$, so the total number of non-Clifford rotations is $R_\mathrm{ASP} = KL$. This yields a $T$-count of $\mathcal{T}_\mathrm{ASP}=\mathcal{T}_\mathrm{RS}(R_\mathrm{ASP})$ per preparation. For the dipole signal, the state has to be prepared controlled, which costs  $\mathcal{T}^\mathrm{c}_\mathrm{ASP}=\mathcal{T}_\mathrm{RS}(2R_\mathrm{ASP})$ $T$-gates. Moreover, with $N^\mathrm{ASP}_\mathrm{layer}$ layers of parallel Pauli exponentials, the $T$-depths are $\mathcal{D}_\mathrm{ASP}=\mathcal{D}_\mathrm{RS}(R_\mathrm{ASP},N^\mathrm{ASP}_\mathrm{layer})$ and $\mathcal{D}^\mathrm{c}_\mathrm{ASP}=\mathcal{D}_\mathrm{RS}(2R_\mathrm{ASP},2N^\mathrm{ASP}_\mathrm{layer})$.

\paragraph{Dipole basis change.} \label{par:dip_basis_change}
To implement the spin-free one-body dipole operator $r_p$, we transform it to its eigenbasis. Thus, we need to implement basis rotations $V_p$ on the $n/2$ spatial orbitals for each spin species. These basis rotations consist of $\frac{n}{2}(\frac{n}{2}-1)$ Givens rotations in total~\cite{clements2016optimal}. Each Givens rotation requires 2 non-Clifford rotations, so in total there are $R_\mathrm{G} = n(n/2-1)$ rotations which decompose into $\mathcal{T}_\mathrm{G}=\mathcal{T}_\mathrm{RS}(R_\mathrm{G})$ $T$-gates.
The Givens rotations form $n/2$ layers~\cite{clements2016optimal}, which leads to a $T$-depth of $\mathcal{D}_\mathrm{G}=\mathcal{D}_\mathrm{RS}(R_\mathrm{G},n/2)$.
Note that $V_p$ is not controlled, as it only changes the measurement basis of the garbage state (see Appendix~\ref{app:garbage_state}).

\paragraph{Total $T$-count and $T$-depth.}
After evaluating the $T$-complexity of the components of the \ac{ATHENA}-algorithm, we are finally in a position to compute the total $T$-counts and $T$-depths.
All signals are obtained on time grids $\{t_k\}$ that are listed in \autoref{tab:hyperparameters}.
The autocorrelation signal requires, for each trial state $m=1,\dots,M$ and sample time $t_k$, an uncontrolled trial-state preparation followed by the controlled evolution. Moreover, the approximate ground-state energy $E_0$ is also obtained from an autocorrelation signal, using the \ac{ASP} state and its own time grid that is also described in \autoref{tab:hyperparameters}.
The dipole signal is measured for each of the $n_p$ non-vanishing dipole components and contains controlled trial- and ground-state preparations, controlled time evolution, and the uncontrolled basis transformation $V_p$ (see \autoref{fig:hadamard_shadow}).
With $N_\mathrm{s}$, $N_\mathrm{s}^{(p)}$ and $N_\mathrm{s}^{(0)}$ numbers of shots per circuit, the total $T$-counts of the 3 signals are
\begin{align}
    \mathcal{T}_\mathrm{A} &= N_\mathrm{s}\sum_{m=1}^{M}\sum_k \lb \mathcal{T}_\mathrm{trial}(d_m) + \mathcal{T}_\mathrm{evo}(t_k)\rb, \\
    \mathcal{T}_\mathrm{D} &= n_p N_\mathrm{s}^{(p)}\sum_{m=1}^{M}\sum_k \lb \mathcal{T}^\mathrm{c}_\mathrm{ASP} + \mathcal{T}^\mathrm{c}_\mathrm{trial}(d_m) \rno\nonumber\\
    &\qquad\qquad\qquad\qquad\lno + \mathcal{T}_\mathrm{evo}(t_k) + \mathcal{T}_\mathrm{G}\rb, \\
    \mathcal{T}_{E_0} &= N_\mathrm{s}^{(0)}\sum_k \lb \mathcal{T}_\mathrm{ASP} + \mathcal{T}^{(0)}_\mathrm{evo}(t_k)\rb.
\end{align}
This yields a total $T$-count of the \ac{ATHENA}-algorithm of $\mathcal{T}_\mathrm{tot} = \mathcal{T}_\mathrm{A}+\mathcal{T}_\mathrm{D}+\mathcal{T}_{E_0}$.
Since the building blocks of a circuit act in sequence, the total $T$-depths $\mathcal{D}_\mathrm{A}$, $\mathcal{D}_\mathrm{D}$, $\mathcal{D}_{E_0}$ and $\mathcal{D}_\mathrm{tot}$ follow by replacing every $\mathcal{T}$ by $\mathcal{D}$.
The deepest circuit is the most expensive single summand, which is typically a dipole signal circuit at the final time $T$.

\paragraph{Error budget.}
In contrast to the iQPE routes below, the errors of the \ac{ATHENA} algorithm are not distributed beforehand, as its main error sources, i.e., the trial-state leakage and the bias of the single-tone fit, are not described by closed-form bounds.
Thus, we exactly cost the circuits of our simulations which meet our accuracy targets  (see \autoref{tab:error_budget}), and which already contain trial-state leakage, Trotter error, the \ac{ASP} ground state, the $E_0$ read-out and shot noise.
The only error source not contained in the simulations is gate synthesis.

A circuit comprises no more than four synthesized blocks, which are, for example, for the dipole signal \ac{ASP}, trial state preparation, time evolution, and $V_p$. When the trial state is prepared using a \ac{QROM}, the rounding of its angles introduces another error of at most $\epsilon_\mathrm{RS}$. These errors are generally minor, and the synthesis error can be reduced at low cost if necessary. Specifically, since the $T$-count per rotation increases logarithmically, reducing $\epsilon_\mathrm{RS}$ by a factor of $10$ would only increase the $T$-count by $3.8$ $T$-gates per rotation.

\subsection{Iterative Quantum Phase Estimation}
For comparison, we examine \ac{iQPE} as outlined in \autoref{sec:competing}~\cite{roggero2019dynamic,kosugi2020linear}. Specifically, we analyze \ac{iQPE} implemented via Trotterization and Qubitization, which follow the same overarching protocol but differ in their encoding of $H$ as a unitary. We first describe the general procedure and subsequently detail the individual encoding schemes toward the end of this section.

\paragraph{Protocol.}
To obtain UV/Vis spectra with \ac{iQPE}, first the dipole state $\ket{\phi_p} = R_p\ket{E_0}/\sqrt{\braket{R_p^2}_0}$ of the centered dipole operator $R_p = r_p - \braket{r_p}_0$ is prepared for each component $p$. Here, $\braket{R_p^2}_0 = \braket{r_p^2}_0 - \braket{r_p}_0^2$ is the variance of $r_p$ in the ground state.
Centering leaves the transition dipoles $\bra{E_j}R_p\ket{E_0} = \bra{E_j}r_p\ket{E_0}$, $j\geq1$, unchanged and removes the ground-state component, $\bra{E_0}R_p\ket{E_0} = 0$, such that no shots are spent on $E_0$.
The outcome histogram yields normalized intensities, i.e., eigenvalue $E_j$, $j\geq1$, is obtained with probability
\begin{align}
    P_p(j) = \frac{|\bra{E_j}r_p\ket{E_0}|^2}{\braket{R_p^2}_0}, \quad
    f_j = \frac{2}{3}\Delta_j \sum_p \braket{R_p^2}_0 P_p(j).
    \label{eq:osc_strength}
\end{align}
To obtain absolute oscillator strengths $f_j$, which the \ac{ATHENA} algorithm gives directly, $\braket{R_p^2}_0$ has to be measured additionally. Moreover, note that the probabilities $P_p(j)$ would usually contain a part that is assigned to the Fej\'er kernel, which we do not account for as described in \autoref{par:iqpe_assumptions} and \autoref{par:iqpe_limitations}.

We implement the semi-classical, single-ancilla variant of iQPE~\cite{griffiths1996semiclassical,dobsicek2007arbitrary}, where an $m$-bit estimate involves applying the controlled unitary $\sum_{k=0}^{m-1}2^k \approx 2^m$ times and substituting the inverse quantum Fourier transform with $m-1$ classically controlled $R_z$ rotations. Because $\ket{\phi_p}$ is a superposition of eigenstates, all $m$ iterations must maintain coherence, meaning each execution constitutes a complete iQPE run and defines the deepest circuit depth. To estimate the probabilities $P_p(j)$, we perform $N_p$ independent runs per component, while $E_0$ is derived from a distinct iQPE run applied to the \ac{ASP} state.

\paragraph{Assumptions.}\label{par:iqpe_assumptions}
As already indicated, we make the following assumptions in favor of iQPE, so that the resources below are lower bounds.
\begin{inparaenum}[(i)]
    \item Each weight falls entirely into the nearest bin to its phase, ensuring deterministic bit extraction without any leakage of weight into adjacent bins via the Fej\'er kernel.
    \item The \ac{ASP} protocol prepares the precise ground state, allowing a single experimental run to directly determine the ground state energy $E_0$.
    \item Energy-related errors do not propagate into the oscillator strengths, maintaining the separation between energy and spectral properties.
    \item The gate synthesis errors of $V_p$, $V_p^\dagger$ and the \ac{LCU} rotations in the dipole state preparation are not charged similar to the \ac{ATHENA} algorithm.
\end{inparaenum}

\paragraph{Limitations.} \label{par:iqpe_limitations}
Our assumptions come with two limitations of \ac{iQPE} that are not reflected in the resources.
First, iQPE resolves eigenvalues to a precision defined by the bin width $w$. The rounding error is half a bin and part of the energy budget $\Delta E$, so that $w \leq 2\Delta E$.
When energy levels are closer than $w$, they are grouped into the same or adjacent bins, causing the histogram to aggregate their weights into a single bin. Yet, these states are treated as distinct lines in our resource estimation. Reducing the bin width below their separation $\delta $ could require additional bits to resolve them accurately.
In contrast, the \ac{ATHENA}-algorithm reports both lines of every pair within the targets (\autoref{tab:error_budget}), since its lines are separated by the trial states rather than by the length of the time series.
Second, in general, the phases $\phi_j$ are not $m$-bit binary fractions.
Instead, their weights spread across neighboring bins in the outcome distribution, following the Fej\'er kernel~\cite{nielsen2010quantum}.
This introduces a bias which might significantly increase errors in the transition dipole moments, even in the limit of infinite measurement shots.
A practical implementation of \ac{iQPE} would therefore likely require additional bits, adapted protocols (such as entanglement-assisted phase estimation~\cite{sakuma2024entanglement}), or a fit of the Fej\'er kernel, all of which are resources that are not included here.

\paragraph{Error budget.}
The excitation energy $\Delta_j = E_j - E_0$ involves two energies whose errors add in the worst case, so we split the excitation energy tolerance of $0.1\,$eV evenly. Thus, we estimate $E_0$ and every $E_j$ to an error of $\Delta E = 0.05\,$eV.
How $\Delta E$ is distributed between the phase resolution and the errors of the implemented unitary depends on the encoding and is explained below.

The protocol calculates an estimated oscillator strength $\tilde{f}_j$ instead of the exact value from \autoref{eq:osc_strength}, given by
\begin{align}
    \tilde f_j = \frac{2}{3}\Delta_j\sum_p \overline{\braket{R_p^2}}_0\,\hat P_p(j),
    \label{eq:f_estimate}
\end{align}
where $\hat P_p(j)$  represents the relative frequency of bin $j$ in $N_p$ iQPE experiments on the state $\tilde{R}_p\ket{E_0}/||\tilde{R}_p\ket{E_0}||$. The state is prepared using the approximate operator $\tilde{R}_p$, while the normalization $\overline{\braket{R_p^2}}_0 = (1\pm\eta)\braket{R_p^2}_0$ is measured separately in the eigenbasis of the dipole operator.

Thus, three errors arise: $\tilde R_p$ deviates from $R_p$, the normalization carries a relative error $\eta$, and $\hat P_p(j)$ is estimated from a finite number of samples.
In the worst case, these errors accumulate, requiring the tolerance $\tau_j=\max(0.2f_j,0.05f_\mathrm{max})$ to satisfy
\begin{align}
    |\tilde f_j - f_j| \leq \delta f_j^\mathrm{dip} + \delta f_j^\mathrm{norm} + \delta f_j^\mathrm{shot} \leq \tau_j,
    \label{eq:f_error}
\end{align}
with
\begin{align}
    \delta f_j^\mathrm{dip} &= \frac{2}{3}\Delta_j\sum_p\lp 2|D_{jp}|\,\epsilon_\mathrm{dip}+\epsilon_\mathrm{dip}^2\rp, \label{eq:df_dip}\\
    \delta f_j^\mathrm{norm} &= \eta\, f_j, \label{eq:df_norm}\\
    \delta f_j^\mathrm{shot} &= \frac{2}{3}\Delta_j\sum_p \braket{R_p^2}_0\,\delta P_p(j). \label{eq:df_shot}
\end{align}
Here, $D_{jp} = \bra{E_j}r_p\ket{E_0}$ and $\delta P_p(j)$ is the statistical error of $\hat P_p(j)$.

The dipole-preparation error arises from the finite precision of the coefficients that are loaded by the block encoding of $R_p$ (\autoref{par:dipole_prep}). We choose $\mu_p$ such that $\|\tilde R_p - R_p\| \leq \epsilon_\mathrm{dip}/2$. Note that the error enters $\tilde f_j$ in two ways, that is through the transition dipoles that the histogram samples and through the norm.
First, by the Cauchy-Schwarz inequality every transition dipole $\tilde D_{jp} = \bra{E_j}\tilde R_p\ket{E_0}$ satisfies $|\tilde D_{jp} - D_{jp}| \leq \epsilon_\mathrm{dip}/2$, so that using the triangle inequality $\big||\tilde D_{jp}|^2 - |D_{jp}|^2\big| \leq |D_{jp}|\,\epsilon_\mathrm{dip} + \epsilon_\mathrm{dip}^2/4$.
Second, the histogram is normalized by the prepared state. Thus, $\hat P_p(j)$ estimates $\tilde P_p(j) = |\tilde D_{jp}|^2/\tilde\nu_p^2$ with $\tilde\nu_p = \|\tilde R_p\ket{E_0}\|$, while the measured $\overline{\braket{R_p^2}}_0$ estimates $\nu_p^2 = \|R_p\ket{E_0}\|^2$ of the exact operator.
Their product therefore deviates from $|\tilde D_{jp}|^2$ by
\begin{align*}
    \big|\nu_p^2\tilde P_p(j) - |\tilde D_{jp}|^2\big|
    &= \tilde P_p(j)\,(\nu_p + \tilde\nu_p)\,|\nu_p - \tilde\nu_p| \\
    &\leq \tilde P_p(j)\,(2\tilde\nu_p + \epsilon_\mathrm{dip}/2)\,\epsilon_\mathrm{dip}/2 \\
    &\leq |\tilde D_{jp}|\,\epsilon_\mathrm{dip} + \epsilon_\mathrm{dip}^2/4 \\
    &\leq |D_{jp}|\,\epsilon_\mathrm{dip} + 3\epsilon_\mathrm{dip}^2/4.
\end{align*}
The equality follows from $\nu_p^2\tilde P_p(j) = (\nu_p^2/\tilde\nu_p^2)\,|\tilde D_{jp}|^2$ and $\nu_p^2 - \tilde\nu_p^2 = (\nu_p + \tilde\nu_p)(\nu_p - \tilde\nu_p)$.
The second line uses that, by the triangle inequality, the norms differ by $|\nu_p - \tilde\nu_p| \leq \|(\tilde R_p - R_p)\ket{E_0}\| \leq \epsilon_\mathrm{dip}/2$, so that $\nu_p \leq \tilde\nu_p + \epsilon_\mathrm{dip}/2$.
The third line uses $\tilde P_p(j) \leq 1$ for the second term and $\tilde P_p(j)\,\tilde\nu_p = |\tilde D_{jp}|^2/\tilde\nu_p \leq |\tilde D_{jp}|$ for the first term, since a single component cannot exceed the norm, $|\tilde D_{jp}|^2 \leq \sum_k |\tilde D_{kp}|^2 = \tilde\nu_p^2$.
The last line uses $|\tilde D_{jp}| \leq |D_{jp}| + \epsilon_\mathrm{dip}/2$ from the first contribution.
Adding the first contribution, which is $|D_{jp}|\,\epsilon_\mathrm{dip} + \epsilon_\mathrm{dip}^2/4$, bounds the error of each component by $2|D_{jp}|\,\epsilon_\mathrm{dip} + \epsilon_\mathrm{dip}^2$. Summing over $p$ then leads to \autoref{eq:df_dip}.

The dipole-preparation and normalization errors are systematic, i.e., they do not average out with the number of shots, and are thus subtracted from the tolerance $\tau_j$, leaving a tolerance of
\begin{align}
    \tau_j^\mathrm{shot} = \tau_j - \delta f_j^\mathrm{dip} - \eta f_j
\end{align}
for shot noise.

The normalization rescales all lines of a component by the same factor, so a single $\eta$ is used for all lines,
\begin{align}
    \eta = 0.3\,\min_{j:\,f_j>0}\frac{\tau_j - \delta f_j^\mathrm{dip}}{f_j}.
\end{align}
Thus, we use $30\%$ of the tolerance that remains after the dipole-preparation error for the estimation of the norm. Since bright lines have a larger absolute error from the same error in the norm, $\eta$ is determined by the lines in the relative-tolerance regime. Note that the value of $30\%$ was determined empirically, minimizing the total $T$-count. Here, different percentages of the tolerance affected the $T$-count only marginally.

The remaining shot budget is evenly divided between the $n_p$ components, as their worst-case errors add linearly in \autoref{eq:df_shot}. This gives the tolerance
\begin{align}
    \delta P_p(j) = \frac{\tau_j^\mathrm{shot}}{n_p\,\frac{2}{3}\Delta_j\braket{R_p^2}_0}
    \label{eq:shot_noise_budget}
\end{align}
on each histogram weight, from which the number of shots is derived in \autoref{par:number_shots_iqpe}.
The synthesis errors of the state-preparation blocks are not charged as already mentioned in assumptions (ii) and (iv).

\paragraph{Dipole state preparation.} \label{par:dipole_prep}
Similar to \ac{ATHENA}, we reduce resources by transforming the dipole operator to its eigenbasis, $r_p = V_p\big(\sum_i a_i Z_i + c_p\big)V_p^\dagger$, where $c_p$ is the coefficient of the identity. The centered operator $R_p = V_p\big(\sum_i a_i Z_i + (c_p - \braket{r_p}_0)\big)V_p^\dagger$ has $L_p$ diagonal terms, which can be implemented via \ac{LCU}~\cite{childs2012hamiltonian}. Here, the 1-norm is $ \alpha_p=\sum_i|a_i| + |c_p - \braket{r_p}_0|$. The PREPARE operation of the \ac{LCU} can be implemented via \ac{QROM} and coherent alias sampling~\cite{babbush2018encoding} with $\mu_p = \lceil\log_2(2\alpha_p/\epsilon_\mathrm{dip})\rceil$ bits. With that, a coefficient is loaded to an error of $\alpha_p/(2^{\mu_p}L_p)$~\cite{babbush2018encoding}, so the implemented operator deviates from $R_p$ by at most $\|\tilde R_p - R_p\|\leq\alpha_p 2^{-\mu_p}\leq\epsilon_\mathrm{dip}/2$. We choose $\epsilon_\mathrm{dip} = 10^{-3}$. The PREPARE circuit starts from the uniform superposition over the $L_p = 2^{k_p}J_p$ ($J_p$ odd) indices, which requires $\lceil 8\log_2 J_p\rceil$ $T$-gates and, for $J_p > 1$, two $R_z$ rotations (Figure 12 of~\cite{babbush2018encoding}). Next to PREPARE, the \ac{LCU} circuit consists of the SELECT operation which is implemented with unary iterations as described in Ref. \cite{babbush2018encoding}. This yields a $T$-count of
\begin{align}
    \mathcal{T}_\mathrm{LCU} &= 2\lb 4(L_p-1) + 4\mu_p + 4\lceil\log_2 L_p\rceil + \lceil 8\log_2 J_p\rceil\rb \nonumber\\
    &\quad + 4(L_p-1) + \mathcal{T}_\mathrm{RS}(R_\mathrm{LCU})
\end{align}
where the $R_\mathrm{LCU} = 4$ rotations of PREPARE and $\mathrm{PREPARE}^\dagger$ form one synthesized block ($R_\mathrm{LCU} = 0$ for $J_p = 1$). The $T$-depth $\mathcal{D}_\mathrm{LCU}$ of the \ac{LCU} is half of the $T$-count beside $\mathcal{T}_\mathrm{RS}(R_\mathrm{LCU})$, which is not changed since the rotations act in sequence.

The block encoding succeeds with probability $p_p = \braket{R_p^2}_0/\alpha_p^2$. The success probability could be increased with amplitude amplification, however, we measure the circuits directly to keep them shallow. This enables a fair comparison with \ac{ATHENA} for an early fault-tolerant setting.
Therefore, a successful preparation costs on average
\begin{align}
    \mathcal{T}_{\mathrm{dip},p} = \frac{1}{p_p}\lb \mathcal{T}_\mathrm{ASP} + 2\mathcal{T}_\mathrm{G} + \mathcal{T}_\mathrm{LCU}\rb,
\end{align}
while the deepest circuit contains only a single trial. (Here, $\mathcal{T}_\mathrm{G}$ is the $T$-count of the Givens rotations as in \autoref{par:dip_basis_change}.) The $T$-depth $\mathcal{D}_{\mathrm{dip},p}$ follows by replacing every $\mathcal{T}$ by $\mathcal{D}$.

\paragraph{Normalization.}
As the histogram is normalized, the norm $\braket{R_p^2}_0$ has to be measured separately to convert the relative oscillator strengths to absolute values. For that, the \ac{ASP} state is measured in the eigenbasis of $r_p$, similar to \ac{ATHENA}.
The mean and variance of the sampled eigenvalues of $r_p$ produce $\braket{r_p}_0$, which also determines the identity term of $R_p$.
To obtain a relative error $\eta$ with confidence $1-\varepsilon$ ($\varepsilon=10^{-3}/n_p$, see below), Bernstein's inequality~\cite{boucheron2013concentration} leads to a shot count of
\begin{align}
    N_\mathrm{norm} = \left\lceil \frac{2\,\mathrm{Var}(R_p^2)\ln(2/\varepsilon)}{\eta^2\braket{R_p^2}_0^2} + \frac{2 R_{p,\mathrm{max}}^2\ln(2/\varepsilon)}{3\eta\braket{R_p^2}_0}\right\rceil.
\end{align}
Here, $R_{p,\mathrm{max}} = \max_\lambda|\lambda - \braket{r_p}_0|$ over the eigenvalues $\lambda$ of $r_p$. Therefore, the $T$-count for the normalization measurement is $\mathcal{T}_{\mathrm{norm},p} = N_\mathrm{norm}(\mathcal{T}_\mathrm{ASP}+\mathcal{T}_\mathrm{G})$\, and its $T$-depth is $\mathcal{D}_{\mathrm{norm},p} = N_\mathrm{norm}(\mathcal{D}_\mathrm{ASP}+\mathcal{D}_\mathrm{G})$.

\paragraph{Number of shots.}\label{par:number_shots_iqpe}
The tolerance $\delta P$ on $P_p(j)$ for the shot-noise is given in \autoref{eq:shot_noise_budget}.
For $N$ lines, there are $K= N n_p$ values that need to be estimated within our tolerance. If each one fails with a probability of at most $(1-c)/K$, the total failure probability is at most $(1-c)$ by the union bound.
To estimate the number of shots, we choose the smaller of the Hoeffding~\cite{hoeffding1963probability} and multiplicative Chernoff~\cite{chernoff1952measure} bounds,
\begin{align}
    N_{j,p} = \min\lp \frac{\ell}{2\delta P^2},\; \frac{3\ell P_p(j)}{\delta P^2}\rp
\end{align}
(for $\delta P > P_p(j)$, the Chernoff term becomes $3\ell/\delta P$).
Here,  $\ell=\ln(2K/(1-c))$, $j=1,\ldots,N$, and we choose a confidence of $c=0.901$. As every run samples the full histogram, the most demanding line sets the shot count for component $p$, i.e., $N_p = \max_j N_{j,p}$.
Together with the $n_p$ normalizations, this gives a success probability for the complete estimate of at least $1-(1-c)-n_p\varepsilon = 0.9$. Note that the normalization is comparatively cheap, so we assign a failure probability of only $10^{-3}$ to this part.

\paragraph{Ground-state energy.}
We assume that the ground state energy $E_0$ is obtained from a single \ac{iQPE} run with the \ac{ASP} state as input state. We choose the number of bits $m$ such that the energy error is within our target $\Delta E$. As the input is an exact eigenstate, iterations do not need to remain coherent and the deepest circuit contains only $2^{m-1}$ applications of the encoded Hamiltonian $U_H$ next to the \ac{ASP}. Moreover, the total $T$-count $\mathcal{T}_{E_0}$ includes $m$ \ac{ASP}s and $\approx 2^m$ applications of $U_H$.

\paragraph{Total $T$-count and $T$-depth.}
Before describing the individual encodings, we give the total $T$-complexity, assuming the cost of one run of the respective encoding is $\mathcal{T}_\mathrm{run}$. The total $T$-count is
\begin{align}
    \mathcal{T}_\mathrm{tot} = \sum_p N_p\lp \mathcal{T}_\mathrm{run} + \mathcal{T}_{\mathrm{dip},p}\rp + \sum_p \mathcal{T}_{\mathrm{norm},p} + \mathcal{T}_{E_0},
\end{align}
whereas the total $T$-depth $\mathcal{D}_\mathrm{tot}$ follows by replacing every $\mathcal{T}$ by $\mathcal{D}$.

For explicit $T$-counts, we choose two different encodings of the Hamiltonian.
First, we use Trotterization, where we use the same first-order formula as for \ac{ATHENA}, so that differences in the resources arise from the different algorithms rather than the encoding. Second, we use qubitization, where $H$ is block encoded in a unitary. This achieves the optimal query complexity at the cost of additional ancillas~\cite{low2019hamiltonian}. Both methods are described in the following.

\subsubsection{Trotterization}
For \ac{iQPE} with Trotterization, $H$ is encoded as an exponential of the form $U=\mathrm{e}^{-\imag Ht}$. To implement this unitary, we use the same first-order Trotter formula as in the \ac{ATHENA} algorithm, which requires $s\geq\lceil t/\tau_\mathrm{max}\rceil$ steps and $2L$ rotations per controlled step. Here, the energy is related to the phase as $E_j = -2\pi \phi_j/t$.
We choose $t\leq 2\pi/(2\lambda)$ with $\lambda=\sum_i|c_i|$ so that the full spectrum lies within one period of the phase.

\paragraph{Error budget.}
The energy error has three contributions~\cite{kivlichan2020improved},
\begin{align}
    \Delta E_\mathrm{TS} + \Delta E_\mathrm{iQPE} + \Delta E_\mathrm{RS}
    &= C\lp\frac{t}{s}\rp^2 + \frac{\pi}{t\,2^m} + \frac{\epsilon_\mathrm{RS}}{t\,2^m} \nonumber\\
    &\leq \Delta E.
    \label{eq:error_const_iqpe}
\end{align}
That is, the Trotter error $\Delta E_\mathrm{TS}$, the iQPE rounding error $\Delta E_\mathrm{iQPE}$ and the gate synthesis error $ \Delta E_\mathrm{RS}$.
Note that for the energy estimate, we assume rounding errors, while assumption (i) only excludes the Fej\'er kernel in the probabilities. Since the distance between grid points is $2\pi/2^m$, the phase is at most half that distance away from a bin, i.e., $\Delta E_\mathrm{iQPE} = \pi/(t\,2^m)$.

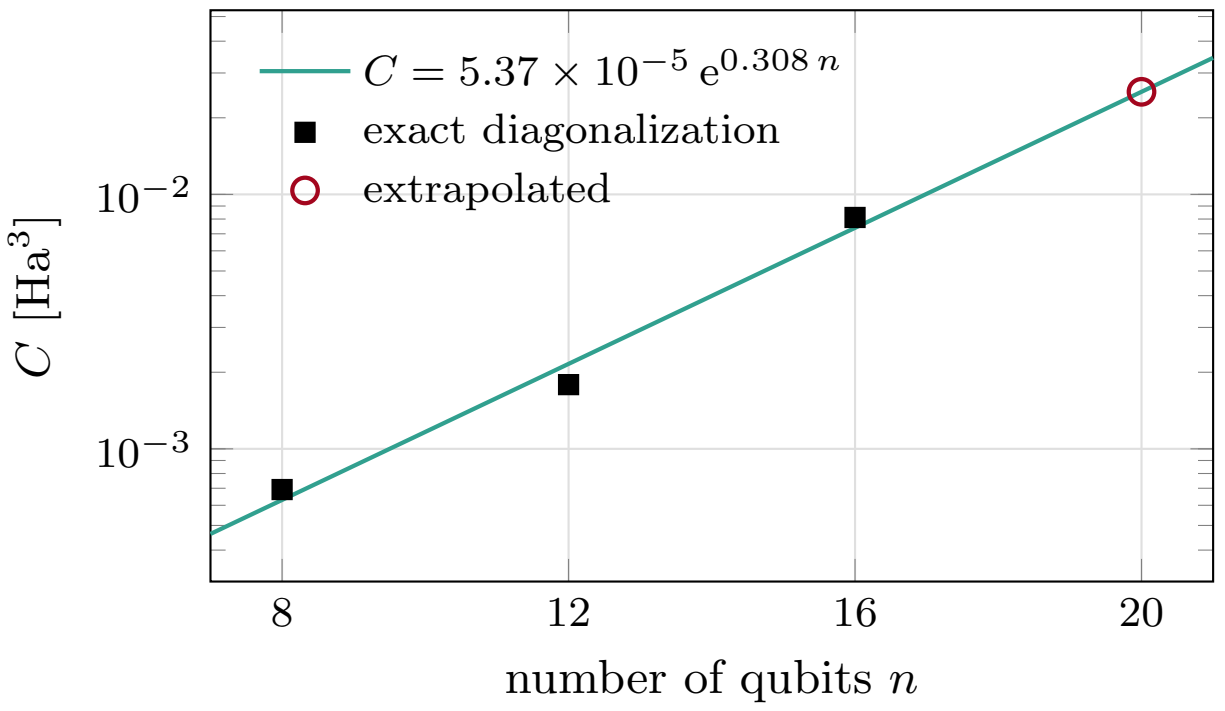
\begin{figure}[ht!]
    \centering
    \begin{tikzpicture}
\begin{axis}[
    width=0.95\linewidth,
    height=0.62\linewidth,
    ymode=log,
    xmin=7, xmax=21,
    xtick={8,12,16,20},
    xlabel={number of qubits $n$},
    ylabel={$C$ [Ha$^3$]},
    grid=major,
    grid style={gray!25},
    tick label style={font=\footnotesize},
    label style={font=\small},
    legend style={font=\footnotesize, draw=none, fill=none, at={(0.03,0.97)}, anchor=north west},
    legend cell align=left,
]
\addplot[Lochinvar, thick, domain=7:21, samples=100]
    {5.371168e-5*exp(0.307749*x)};
\addlegendentry{$C = 5.37\times10^{-5}\,\mathrm{e}^{0.308\,n}$}
\addplot[only marks, mark=square*, mark size=1.8pt, black]
    coordinates {(8,6.919330e-4) (12,1.788059e-3) (16,8.115096e-3)};
\addlegendentry{exact diagonalization}
\addplot[only marks, mark=o, mark size=2.4pt, thick, myRed]
    coordinates {(20,2.530130e-2)};
\addlegendentry{extrapolated}
\end{axis}
\end{tikzpicture}
    \caption{\label{fig:trotter_constant_extrapolation}\textbf{Trotter error constants.} Constants $C$ of the first-order Trotter formula obtained numerically for 8, 12 and 16 qubits (squares), and the exponential fit $C=A\,\mathrm{e}^{bn}$ used to extrapolate to 20 qubits (circle).}
\end{figure}

Moreover, the Trotter error depends on the Trotter error constant $C$.
Following Refs.~\cite{gunther2025phase,stockinger2026sample}, we determine this constant numerically as follows.
We compute the effective Trotter Hamiltonian for $E_0,\dots,E_N$ and compare the effective energies with the exact ones.
For the Trotter Hamiltonian, we choose a single Trotter step for different time steps $h\in\{10^{-3},10^{-2},10^{-1}\}$.
The error constants can then be obtained as $C_j = \mathrm{mean}_h|E_j-E_j^\mathrm{eff}|/h^2$. Here, we choose the largest constant $C =\max_j C_j$ as a common upper bound for all states.
This is feasible up to 16 qubits, while for 20 qubits we use an extrapolated constant $C = A\,\mathrm{e}^{bn}$ (\autoref{fig:trotter_constant_extrapolation} and \autoref{tab:resource_parameters}).

Instead of fixing the errors of the contributions in \autoref{eq:error_const_iqpe}, we let the optimization below distribute $\Delta E$ such that the $T$-count is minimized.

\paragraph{$T$-count.}
One \ac{iQPE} run consists of $R_\mathrm{run} = 2^m \times 2Ls + (m-1)$ rotations, which are synthesized as one block $\mathcal{T}_\mathrm{run}=\mathcal{T}_\mathrm{RS}(R_\mathrm{run})$.
We minimize the $T$-count $\mathcal{T}_\mathrm{run}$ over $(t, s, m, \epsilon_\mathrm{RS})$ with $\epsilon_\mathrm{RS}\leq 10^{-3}$ under the error constraint (see \autoref{eq:error_const_iqpe}) using COBYLA~\cite{powell1994direct}.
As the optimization might only reach local minima, we conduct a grid search around the optimum afterward.
As for the \ac{ATHENA} algorithm, the $T$-depth of a run is $\mathcal{D}_\mathrm{run}=\mathcal{D}_\mathrm{RS}(R_\mathrm{run},2N_\mathrm{layer}+m-1)$, where $N_\mathrm{layer}$ counts the layers of parallel Pauli exponentials in the $2^m s$ Trotter steps. Note that the $m-1$ feedback rotations are executed in sequence.
Since only rotations of Pauli strings with disjoint support can be executed in parallel, the $T$-depth is only slightly lower than the $T$-count.

\subsubsection{Qubitization}
For \ac{iQPE} with qubitization, the Hamiltonian is exactly encoded into a unitary walk operator~\cite{low2019hamiltonian}.
Starting from the Pauli decomposition $H=\sum_{i=1}^L c_iP_i$ (excluding the identity term) with $\lambda=\sum_i|c_i|$, an \ac{LCU} block encoding is built. The \ac{LCU} consists of the PREPARE operator, $\mathrm{PREP}\ket{\boldsymbol{0}}=\sum_i\sqrt{|c_i|/\lambda}\,\ket{i}$, acting on $\lceil\log_2L\rceil$ ancilla qubits, and the SELECT operator, $\mathrm{SEL}=\sum_i\ket{i}\bra{i}\otimes\mathrm{sgn}(c_i)P_i$ that implements the Pauli strings for the respective coefficients. Together, $\mathrm{PSP}_H=\mathrm{PREP}^\dagger\,\mathrm{SEL}\,\mathrm{PREP}$ satisfies $(\bra{\boldsymbol{0}}\otimes\mathbb{I})\,\mathrm{PSP}_H\,(\ket{\boldsymbol{0}}\otimes\mathbb{I})=H/\lambda$.
PSP$_H$ acts as reflection on a two-dimensional subspace, and can be combined to a rotation with another reflection about the ancilla state $\ket{\boldsymbol{0}}$
\begin{align}
    U=\mathrm{PSP}_H\,\lp2\ket{\boldsymbol{0}}\bra{\boldsymbol{0}}-\mathbb{I}\rp.
\end{align}
This walk operator $U$ acts on eigenstate $\ket{\boldsymbol{0}}\ket{E_j}$ as a rotation in a two-dimensional subspace with eigenvalues $e^{\pm i\theta_j}$ where $\theta_j=\arccos(E_j/\lambda)$.
Thus, the energies are exactly encoded as $E_j=\lambda\cos\theta_j$ without any Trotter error.
Since $|\mathrm{d}E_j/\mathrm{d}\theta_j|=\lambda|\sin\theta_j|\le\lambda$, the phase has to be resolved to $\Delta E/\lambda$. Therefore, the number of applications of $U$, and hence the cost, scales with $\lambda/\Delta E$.

The PREPARE routine is usually implemented via \ac{QROM} while unary iterations are used for the SELECT part. Details on the implementation can be found elsewhere, e.g. in Ref. \cite{babbush2018encoding}. These subroutines already consist of Clifford and $T$-gates, where a Toffoli gate is decomposed into 4 $T$-gates~\cite{gidney2018halving}.

\paragraph{Error budget.}
For this encoding, the energy error has two different sources. First, an error arises due to rounding the phase $\theta_j$ to the nearest of the $2^m$ grid points. Second, there is a finite precision $\epsilon_\mathrm{PREP}$ of the coefficients loaded by the PREPARE oracle via \ac{QROM}~\cite{babbush2018encoding,stockinger2026sample}.
In the worst case, both errors add,
\begin{align}
    \lambda\lp\frac{\pi}{2^m} + \epsilon_\mathrm{PREP}\rp \leq \Delta E.
\end{align}
Choosing $\epsilon_\mathrm{PREP} = \Delta E/(2\lambda)$ yields
\begin{align}
    m &= \left\lceil\log_2\frac{2\pi\lambda}{\Delta E}\right\rceil
\end{align}
\ac{iQPE} bits and
\begin{align}
    \mu &= \left\lceil\log_2\frac{2\lambda}{\Delta E} + \log_2\lp1+\frac{\Delta E^2}{4\lambda^2}\rp\right\rceil
\end{align}
bits for the coefficients.
Moreover, next to the $m-1$ feedback rotations, each PREPARE contains two $R_z$ rotations for its uniform superposition (Fig.~12 of~\cite{babbush2018encoding}), i.e., $R_U = 4$ rotations per walk step. All $2^m R_U + m - 1$ rotations of a run are synthesized as one block with budget $\epsilon_\mathrm{RS}$ which we do not charge against $\Delta E$ as for \ac{ATHENA}.

\paragraph{$T$-count.}
With $L = 2^kJ$ ($J$ odd) Pauli strings in $H$, one controlled application of $U$ costs
\begin{align}
    \mathcal{T}_U &= \underbrace{2\lb4(L+\mu)+2k+\lceil10\log_2J\rceil\rb}_{\mathrm{PREP},\,\mathrm{PREP}^\dagger} + \underbrace{4L-4}_{\mathrm{SEL}} \nonumber\\
    &\quad + \underbrace{4\lp2\lceil\log_2L\rceil+2\mu\rp}_{\mathrm{reflection}}
\end{align}
$T$-gates~\cite{babbush2018encoding,gidney2018halving}. The reflection operation utilizes a chain composed of $2\lceil\log_2L\rceil+2\mu$ auxiliary AND gates, with each gate requiring 4 $T$-gates to implement. Consequently, one run costs $\mathcal{T}_\mathrm{run} = 2^m\mathcal{T}_U + \mathcal{T}_\mathrm{RS}(2^m R_U + m-1)$, where $R_U=4$ when $J > 1$, and  $R_U=0$ for the special case $J = 1$.

The $T$-depth associated with each walk step, denoted $\mathcal{D}_U$, is given by $2[2(L+\mu)+2k+\lceil10\log_2J\rceil/2] + 2L-2+2(2\lceil\log_2L\rceil+2\mu)$. This represents approximately half of the total $T$-cost $\mathcal{T}_U$, assuming each AND gate has a $T$-depth of 2. When adding the arbitrary single-qubit rotations that are executed sequentially, the overall $T$-depth for a complete run becomes $\mathcal{D}_\mathrm{run}=2^m\mathcal{D}_U+\mathcal{T}_\mathrm{RS}(2^mR_U+m-1)$.

\begin{table}[ht!]
\centering
\caption{\label{tab:resource_parameters}\textbf{Parameters of the resource estimation.} Trotter error constants $C$ (in Ha$^{3}$) are listed for 8 / 12 / 16 / 20 qubits; the 20-qubit value is extrapolated with $C=5.37\times10^{-5}\,\mathrm{e}^{0.308\,n}$.}
\newcolumntype{P}[1]{>{\begin{minipage}[c]{#1}\raggedright\arraybackslash\strut}l<{\strut\end{minipage}}}
\begin{tabular*}{\linewidth}{@{\extracolsep{\fill}}P{0.52\linewidth}P{0.40\linewidth}@{}}
\toprule
Parameter & Value \\
\midrule
Synthesis error per block $\epsilon_\mathrm{RS}$ & $10^{-3}$ \\
Trotter step cap $\tau_\mathrm{max}$ & 0.2 \\
Energy target per state $\Delta E$   & 0.05\,eV \\
Dipole-preparation error $\epsilon_\mathrm{dip}$ & $10^{-3}$ \\
Intensity target $(\epsilon_\mathrm{rel}, \epsilon_\mathrm{abs})$ & (0.2, 0.05 $f_\mathrm{max}$) \\
Normalization share / $\varepsilon$ / $c$ & 0.3 / $10^{-3}/n_p$ / 0.901 \\
Overall confidence & 0.9 \\
Trotter error constant $C$ & $6.92\times10^{-4}$ / $1.79\times10^{-3}$ / $8.12\times10^{-3}$ / $2.53\times10^{-2}$ \\
\bottomrule
\end{tabular*}
\end{table}

\subsection{Results\label{app:resource_results}}

\begin{figure}[ht!]
    \centering
    \includegraphics[width=\linewidth]{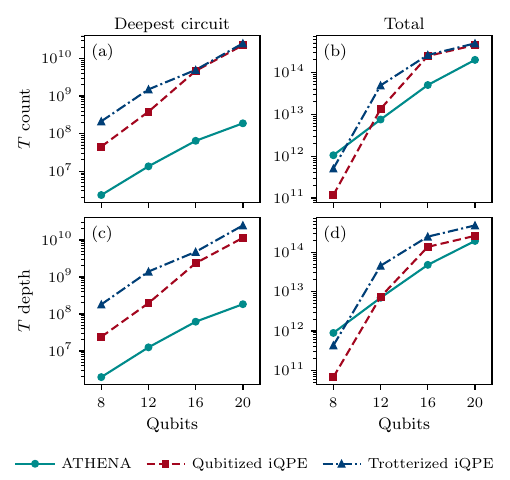}
    \caption{\label{fig:resources}\textbf{Resources of \ac{ATHENA} and \ac{iQPE} for azulene.}
    $T$-count (a, b) and $T$-depth (c, d) of the deepest circuit (a, c), and of all circuits and shots together (b, d).
    All methods obtain the $N=10$ lowest excitation energies within $0.1\,$eV and their oscillator strengths within $\max(0.2f_j, 0.05 f_\mathrm{max})$.}
\end{figure}

\autoref{fig:resources} provides the absolute resources of the different methods.
The deepest \ac{ATHENA} circuits grow from $\sim10^6$ to $\sim10^8$ $T$-gates between 8 and 20 qubits (\autoref{fig:resources}(a)). In contrast, the deepest \ac{iQPE} circuits grow from $\sim10^7$ (qubitized) and $\sim10^8$ (Trotterized) to $\sim10^{10}$ and $\sim10^{10}$ $T$-gates, respectively.
For \ac{ATHENA} and Trotterized \ac{iQPE}, the $T$-depth is $85$ to $97\,\%$ of the $T$-count (\autoref{fig:resources}(c)), since the Pauli rotations of the product formula barely parallelize.
For qubitized \ac{iQPE}, it is about half of the $T$-count, since most of its $T$-gates come from AND gates, whose 4 $T$-gates have a $T$-depth of 2.
Hence, the $T$-depth shows the same trends as the $T$-count.\\

The total $T$-counts (\autoref{fig:resources}(b)) are within an order of magnitude of each other.
At 8 qubits, qubitized \ac{iQPE} requires a lower total $T$-count than \ac{ATHENA}, while at 12, 16 and 20 qubits it requires up to $5$ times more.
Trotterized \ac{iQPE} requires  up to $7$ times more $T$-gates than \ac{ATHENA} in total.
The total $T$-depths (\autoref{fig:resources}(d)) follow the same pattern.
Thus, \ac{ATHENA} uses up to 2 orders of magnitude shallower circuits at the same total runtime as \ac{iQPE}.

\begin{acronym}

\acro{ASP}{adiabatic state preparation}
\acro{ATHENA}{Autocorrelation and Transition Hadamard tests for ENergies and Absorption}

\acro{BK}{Bravyi-Kitaev}

\acro{CASCI}{complete active space configuration interaction}
\acro{CASSCF}{complete active space self-consistent field}
\acro{CCSD}{coupled-cluster singles and doubles}
\acro{CI}{configuration interaction}

\acro{DDMRG}{dynamical density matrix renormalization group}
\acro{DMRG}{density matrix renormalization group}
\acro{DFT}{density functional theory}

\acro{EOMCC}{equation-of-motion coupled cluster}

\acro{GSE}{ground-state energy}
\acroplural{GSE}[GSEs]{ground-state energies}

\acro{HF}{Hartree-Fock}

\acro{iQPE}{iterative Quantum Phase Estimation}

\acro{LCU}{linear combination of unitaries}

\acro{MP2}{second-order M{\o}ller-Plesset perturbation theory}
\acro{MPO}{matrix product operator}
\acro{MPS}{matrix product state}

\acro{NISQ}{noisy intermediate-scale quantum}

\acro{PEPS}{projected entangled pair state}

\acro{QCELS}{quantum complex exponential least squares}
\acro{QPE}{quantum phase estimation}
\acro{QROM}{quantum read-only memory}

\acro{SCCR}{self-consistent configuration recovery}
\acro{SCI}{selected configuration-interaction}
\acro{SPAM}{state preparation and measurement}
\acro{SD}{subsystem diagonalization}

\acro{TQG}{two-qubit gate}
\acroplural{TQG}[TQGs]{two-qubit gates}
\acro{TDDFT}{time-dependent density functional theory}
\acro{TDDMRG}{time-dependent density matrix renormalization group}
\acro{TDVP}{time-dependent variational principle}
\acro{TEPAI}{time evolution by path-integral sampling}
\acro{TETRIS}{time evolution through random independent sampling}

\acro{VQA}{variational quantum algorithm}
\acro{VQE}{variational quantum eigensolver}

\acro{ZNE}{zero-noise-extrapolation}

\end{acronym}

\end{document}